\documentclass[aps,pra,reprint,superscriptaddress,nofootinbib,longbibliography, raggedbottom]{revtex4-2}

\usepackage[dvipsnames,svgnames,x11names]{xcolor}

\usepackage{makecell}
\usepackage{multirow}
\usepackage{graphicx}
\usepackage{algorithm}
\usepackage{algpseudocode}

\usepackage{amsmath}
\usepackage{xcolor}
\usepackage[
    colorlinks=true,
    linkcolor=blue,
    citecolor=blue,
    urlcolor=blue
]{hyperref}

\usepackage{physics}

\usepackage{dblfloatfix}
\usepackage{booktabs}
\usepackage{tikz}
\usetikzlibrary{decorations.pathmorphing}
\usetikzlibrary{arrows.meta}
\usetikzlibrary{calc}
\usetikzlibrary{math}
\usepackage{longtable}
\usepackage{amsthm}
\usepackage{float}
\usepackage{bbm}
\usepackage{amssymb}

\newtheorem{theorem}{Theorem}

\newtheorem{proposition}[theorem]{Proposition}
\newtheorem{corollary}[theorem]{Corollary}

\usepackage[english]{babel}

\theoremstyle{definition}
\newtheorem{definition}[theorem]{Definition}
\theoremstyle{plain}

\definecolor{cOrange}{RGB}{230,159,50}
\definecolor{green}{RGB}{0, 150, 45}

\begin{document}
\title{Banana codes: High-Rate Planar Quantum Error Correction}

\author{Yosi Atia}
\email[Corresponding author: ]{yosi.atia@qedma.com}
\affiliation{Qedma Quantum Computing, Tel Aviv, Israel}

\author{Dorit Aharonov}
\affiliation{Qedma Quantum Computing, Tel Aviv, Israel}
\affiliation{The Benin School of Computer Science and Engineering, Hebrew University, Jerusalem, Israel}

\author{Zvika Brakerski}
\affiliation{Qedma Quantum Computing, Tel Aviv, Israel}
\affiliation{Faculty of Mathematics and Computer Science,
Weizmann Institute of Science, Israel}

\author{Maor Shutman}
\affiliation{Qedma Quantum Computing, Tel Aviv, Israel}

\author{Oded Kenneth}
\affiliation{Qedma Quantum Computing, Tel Aviv, Israel}
\affiliation{Department of Physics, Technion, Haifa, Israel}

\author{Netanel Lindner}
\affiliation{Qedma Quantum Computing, Tel Aviv, Israel}
\affiliation{Department of Physics, Technion, Haifa, Israel}

\author{Omri Golan}
\affiliation{Qedma Quantum Computing, Tel Aviv, Israel}

\begin{abstract}
We introduce \textit{Banana codes}, a family of non-CSS $[[5\ell,2\ell,3]]$ ($\ell\geq 3$) quantum error-correcting codes, exhibiting favorable qubit overhead and connectivity requirements for near-term implementations. The codes admit a highly local block-like structure, where a pair of logical qubits is supported around each of $\ell$ five-qubit banana-shaped unit cells of a heavy-hexagonal lattice.  Accordingly, the codes have a \textit{local} distance 3: any number of sufficiently separated errors can be corrected with a local decoder, and the marginal probability for a logical error on any specified logical qubit is independent of the code size $\ell$. With weight-5 stabilizers, the $40\%$ encoding rate of Banana codes nearly saturates an asymptotic upper bound of $\approx42.9\%$, and significantly exceeds the $1/3$ upper bound on weight-5, distance-3 CSS codes. 
Globally, the codes are defined on tori (or 1-dimensional strips or M\"obius strips), which can be cut to obtain a planar code with asymptotically unchanged  rate.
We construct two fault-tolerant syndrome extraction circuits that respect the high rate and locality of the codes. The first circuit has a net rate \(2/11\), including syndrome and flag qubits, and a (bulk) planar connectivity graph with maximal degree four, suited for existing super-conducting qubit platforms. The second circuit uses mutual-flagging to achieve a higher net rate \(1/4\), at the cost of a thickness-2 connectivity graph with maximal degree six. This circuit is suited for trapped ion and neutral atom platforms, as well as upcoming super-conducting qubit devices with top and bottom couplers. Both circuits are benchmarked in memory simulations at physical error rate \(p=10^{-3}\) and different idle error rates, showing logical error rates per logical qubit per round  close to those of the distance-3 surface code, while maintaining  $3.1\times$ and $4.3\times$ improvements in net rate.

\end{abstract}


\maketitle

\section{Introduction}

Quantum error correction is essential for suppressing physical noise to levels compatible with large-scale quantum computation. As quantum computing hardware  quickly evolves, there is an acute need for suitable error correction schemes, encompassing code design, syndrome-extraction circuits, logical  gates, and decoders. In particular, different quantum computing architectures may favor error correction schemes  with specific properties that go beyond qubit numbers and distance. Indeed, there is paramount importance to implementation-level considerations such as code rate, net rate (ratio of  logical to physical qubits, including ancillas),  physical qubit connectivity,  circuit depth, and decoder latency. These properties are often competing: an error correction scheme suited to a specific hardware platform and logical circuit may be poorly suited to  other settings. Fault-tolerant quantum computing is therefore unlikely to rely on a single universally optimal error correction scheme, but rather on a collection of  schemes occupying different points in the tradeoff space between logical error rate, net rate, connectivity, and other operational parameters.

This work introduces a family of codes with distance $3$, i.e.\ ones that correct an arbitrary single qubit error. This is a parameter regime that has been studied extensively due to  its simplicity and low requirements, including small code blocks, modest qubit overheads and
shallow syndrome-extraction circuits.  But even in this seemingly narrow regime, many different codes with various properties have been suggested.

The $[[5,1,3]]$ perfect code protects one logical qubit using the minimum possible number of code qubits~\cite{laflamme1996perfect}, whereas the $[[7,1,3]]$ Steane code~\cite{steane1996multiple} uses additional qubits in exchange for a Calderbank–Shor–Steane (CSS) structure \cite{steane1996multiple,calderbank1996good} that facilitates fault-tolerant state preparation, syndrome extraction, and logical operations~\cite{steane1996error,reichardt2021fault}. Higher encoding rates are possible within finite distance-$3$ blocks: for example, the $[[15,7,3]]$ quantum Hamming code~\cite{steane1996error} protects seven logical qubits, and fault-tolerant serial syndrome extractions  have been constructed using only two additional qubits~\cite{chao2018quantum}. At the opposite architectural extreme, a distance-$3$ rotated surface-code patch encodes one logical qubit in nine code qubits and is commonly implemented with eight additional syndrome qubits, sacrificing encoding  rate in exchange for geometrically local, low-degree syndrome extraction~\cite{fowler2012surface,krinner2022realizing}. More recently, higher-rate codes with distance $3$ and beyond have been developed for planar square-grid architectures, including  directional tile codes ~\cite{gu2026nearest} and vine codes~\cite{nixon2026vine}, which aim to combine improved encoding rate with syndrome extraction based on local nearest-neighbor interactions. These examples illustrate that even at a fixed distance, practical code selection involves competing requirements including encoding and net rates, connectivity, check-measurement overhead, and the availability of fault-tolerant logical operations. 

\begin{figure} [!t]
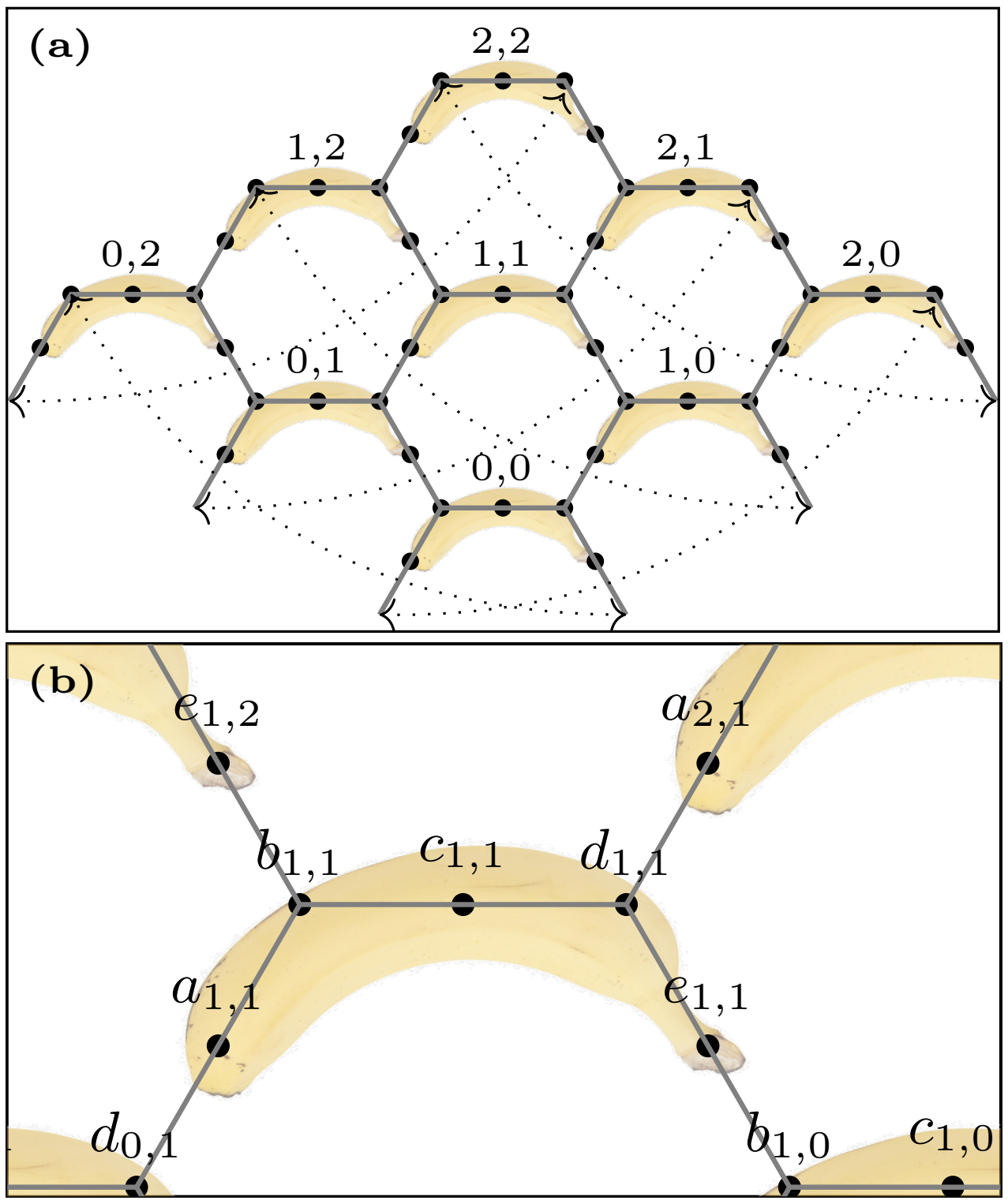

    \centering
    \scalebox{1.52}{%
    \shortstack[c]{%
        \input{figs/Banana_no_labels.tikz}\\[-0.5mm]        \hspace{0.12cm}\input{figs/one_banana.tikz}
    }%
    }
    \caption{Qubit layout for the $\ell=9$ banana code on the $3\times 3$ torus, with code parameters $[[45,18,3]]$. \textbf{(a)} Code qubits positioned on a heavy-hex lattice with periodic boundary conditions. \textbf{(b)} Physical qubits $a$-$e$ in the $(1,1)$ banana. Qubits of types $b$ and $d$ sit on the vertices of the hexagonal lattice, and are associated with logical qubits, while qubits of types $a,c,e$ sit on the edges of the hexagonal lattice, and are associated with stabilizer generators, see Fig.~\ref{fig:Stabs_and_ops}. }
    \label{fig:2d3x3}
\end{figure}

\textbf{Our Contribution.} In this work, we introduce \textit{Banana codes}: a family of high-rate  non-CSS stabilizer codes with parameters $[[5\ell,2\ell,3]]$ ($\ell\ge3$), and stabilizer generators of weight  5.  In a toric realization, physical qubits are placed on a heavy-hex lattice with periodic boundary conditions, composed of $\ell$ banana-shaped unit cells with five qubits each, see Fig.~\ref{fig:2d3x3}. We also construct a planar version of the code by cutting the torus and modifying selected stabilizers, preserving the asymptotic encoding rate $2/5$, as well as Banana codes on 1D strips and M\"obius strips.

The above code parameters precisely match those of $\ell$ independent blocks of a non-existent ``$[[5,2,3]]$" code, which is excluded based on the quantum Singleton bound~\cite{knill1997theory}. Moreover, similar to such a block encoding, Banana codes have a `local distance' of 3: any number of single-qubit errors can be corrected, provided their pairwise
separation exceeds a small distance independent of $\ell$. Banana codes can therefore be viewed as circumventing bounds on small codes by collectively encoding multiple ``$[[5,2,3]]$" blocks, each corresponding to a single banana. 

Note that a large Banana code with $\ell\gg1 $ has identical code parameters to $t$ blocks of Banana codes with $\ell'=\ell/t$; the former is useful as it reduces the boundary
overhead of the planar construction, so the planar encoding rate approaches \(2/5\) as the code size grows.

Our code construction  is performed  within the coherent parity-check (CPC) framework~\cite{roffe2018protecting}, where stabilizer codes are defined via encoding circuits rather than stabilizer generators.  The low depth and short-range interactions of the CPC-encoder we construct  lead to a code with highly local stabilizers \textit{and} logical operators, where two logical qubits are supported on a small neighborhood of each 5-qubit banana. Distinct constructions leading to codes with a similar local structure were reported in Refs.~\cite{ollivier2003convolutional,forney2007convolutional,old2024liftconnected}.

\begin{figure}[!hbt]
    \centering
    \begin{tikzpicture}
      \node[anchor=south west,inner sep=0pt,outer sep=0pt] (plot) at (0,0)
        {\includegraphics[width=\linewidth]{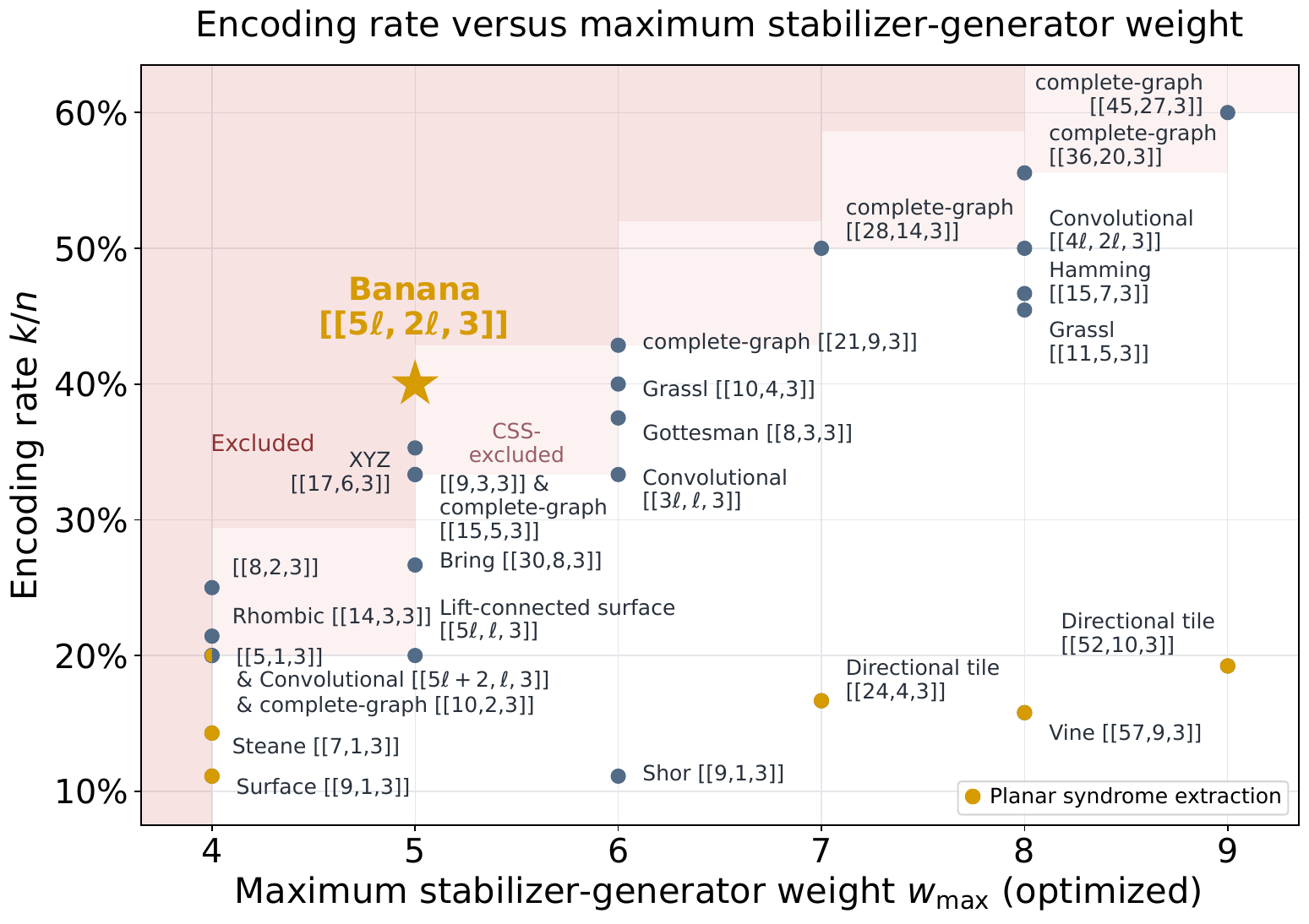}};
      \begin{scope}[x={(plot.south east)},y={(plot.north west)},overlay]
        \def\plotpatch#1#2#3{\begin{scope}\clip #1 rectangle #2;
          \node[anchor=south west,inner sep=0pt,outer sep=0pt] at #3
            {\includegraphics[width=\linewidth]{banana_rate_weight.pdf}};
          \end{scope}}
        \plotpatch{(.158,.503)}{(.248,.537)}{(0,-.243)}
        \plotpatch{(.351,.518)}{(.438,.548)}{(0,-.032)}
        \plotpatch{(.351,.491)}{(.438,.5185)}{(0,-.061)}
        \plotpatch{(.158,.78947)}{(.248,.82347)}{(0,.28647)}
        \plotpatch{(.351,.52913)}{(.438,.58613)}{(0,.03813)}
      \end{scope}
    \end{tikzpicture}
    \caption{
Encoding rate $k/n$ versus maximum stabilizer-generator
weight $w_{\mathrm{max}}$, optimized over generating sets,
for representative distance-$3$ stabilizer codes.
Darker red shading denotes parameters excluded for all
stabilizer codes; lighter red shading denotes an additional
region excluded for CSS codes \cite{wei2026lowweight}.
Gold markers indicate codes with a known maximal-degree-4 planar 
syndrome-extraction circuit; codes with a local block-like structure are parameterized by $\ell$.
The Banana family, highlighted by a star,  admits both properties while achieving a near-optimal rate-weight combination asymptotically. 
Details regarding  indicated codes, weight optimization, excluded regions,
and syndrome extraction circuits appear in
Appendix~\ref{apndx:code-comparison}.
}
    \label{fig:rate-weight}
\end{figure}

Following Ref.~\cite{wei2026lowweight}, we find that despite their planarity and block-like locality, Banana codes admit a potentially optimal combination of a high encoding rate with low-weight
stabilizer generators (leading to low logical error rates, as discussed below). Indeed, as shown in Fig.~\ref{fig:rate-weight}, any distance-$3$ stabilizer code
with rate $> 5/17\approx29.4\%$ must have a maximum stabilizer-generator weight $w_{\mathrm{max}}\geq 5$; Banana codes attain this optimal $w_{\mathrm{max}}$ with a much higher rate $2/5=40\%$, close to an asymptotic upper bound $3/7\approx42.9\%$
for $w_{\mathrm{max}}=5$  \cite{wei2026lowweight}. The non-CSS structure of Banana codes is essential for this weight-rate combination:
distance-$3$ CSS codes with rate $>1/3$
already require $w_{\mathrm{max}}\geq 6$. The weight-rate combination of Banana codes is especially notable relative to known codes with a similar local block-like structure (parameterized by $\ell$ in Fig.~\ref{fig:rate-weight}) \cite{ollivier2003convolutional,forney2007convolutional,old2024liftconnected}, and even more so relative to known codes admitting similar low-degree  planar syndrome extraction circuits (gold markers in Fig.~\ref{fig:rate-weight}), including recently proposed vine codes and directional tile codes \cite{nixon2026vine,gu2026nearest}.

\begin{table}[t]
\centering
\renewcommand{\arraystretch}{1.13}
\begin{tabular*}{\columnwidth}{@{\extracolsep{\fill}}l@{\quad}lcc@{}}
\hline\hline
\multicolumn{2}{l}{} & \makecell{Planar \\ circuit} & \makecell{Thickness-2 \\ circuit} \\
\hline
\multicolumn{2}{@{}l}{Graph thickness (bulk)} & 1 & 2 \\
\multicolumn{2}{@{}l}{Average qubit degree} & $36/11\approx3.27$ & $33/8\approx4.13$ \\
\multicolumn{2}{@{}l}{Maximum qubit degree} & 4 & 6 \\
\multicolumn{2}{@{}l}{2q-gate layers per round} & 8 & 7 \\
\multicolumn{2}{@{}l}{Net rate} & $2/11$ & $1/4$ \\
\hline
\hline
\multicolumn{4}{c}{Relative to Surface-17:} 
\\
\hline
\multicolumn{2}{@{}l}{Net rate} & $3.1\times$ & $4.3\times$ \\
\multirow{2}{*}{$p_{\rm L}$ at $p=10^{-3}$} & $p_{\rm idle}=p/10$ & $0.8\times$ & $0.8\times$ \\
 & $p_{\rm idle}=p/2$ & $1.5\times$ & $1.3\times$ \\
\hline\hline
\end{tabular*}
\caption{ Specifications and performance of two syndrome-extraction circuits for Banana codes.
Bulk graph thickness counts the minimum number of planar layers of couplings, ignoring boundary conditions. The last three rows compare to the 17-qubit syndrome-extraction circuit of the distance-3 surface code~\cite{tomita2014low}. The
logical error rate $p_{\rm L}$ per logical qubit and stabilizer-measurement round is computed for all circuits using the Tesseract decoder \cite{beni2025tesseract}, at an error rate $p=10^{-3}$ for physical operations, and two values for the physical idle error rate $p_{\rm idle}$. Simulation details can be found in Sec.~\ref{sec:results}.} 
\label{tbl:ft_properties}\end{table}

We develop two flag-based fault-tolerant syndrome-extraction circuits for Banana codes. These are defined on tori, and extend to planar Banana codes by the cutting procedure described above. First, based on the flag-bridge approach \cite{lao2020fault}, we introduce a \textit{planar extraction circuit}, with a (locally) planar interaction graph of average degree $\approx 3.27$ and maximal degree $4$. This circuit is compatible with current superconducting qubit technology, and yields a net rate of $2/11\approx18\%$ logical qubits per physical qubit. To further increase net rate to $1/4$, we follow the mutual-flagging approach \cite{reichardt2021fault} and define a \textit{thickness-2 extraction circuit}, where the edges of the interaction graph split into two non-overlapping (locally) planar subsets, coupling qubits within a banana or in neighboring bananas.  The latter circuit is suited to trapped-ion and neutral-atom platforms, as well as upcoming superconducting-qubit hardware with top and bottom layers of couplers \cite{bravyi2024high}.

Both the planar and thickness-2 circuits involve parallelized stabilizer-measurement  extraction schedules, and we evaluate their logical error rates under circuit-level noise with different levels of idle-qubit errors. As shown in  Tab.~\ref{tbl:ft_properties}, these circuits produce a logical memory that approximately matches and even improves on the logical error rate of the distance-3 Surface code memory, while reducing the required numbers of physical qubits by  about $ 3-4\times$. Though the code is non-CSS, it supports a one-shot projective logical readout, enabled by local error detection. These properties make Banana codes appealing for early fault-tolerant quantum computation.

\textbf{Paper Organization.}
The rest of the paper is organized as follows.
Section~\ref{sec:code_definition} defines Banana codes on the torus, plane and (M\"obius) strip via the CPC framework, obtaining their stabilizers and logical operators, and establishes local error correction guarantees.
Section~\ref{sec:synd_extract_readout} presents two fault-tolerant implementations, detailing their qubit connectivity, syndrome-extraction circuits, state preparation, and logical readout.
Section~\ref{sec:results} describes our simulation methodology and evaluates logical error rates, including a characterization of the low weight and locality of correlated logical errors.

\section{Banana codes\label{sec:code_definition}}

We construct Banana codes using the CPC framework~\cite{roffe2018protecting,chancellor2023graphical,Roffe2019quantum}. Readers interested only in the resulting code may skip directly to Section \ref{sec:torus}, where we give its stabilizers and logical operators.

\subsection{CPC codes}
The \textit{coherent parity-check} (CPC) framework provides  a circuit-based construction of  stabilizer codes in which the starting point is an encoding circuit rather than a prescribed set of commuting stabilizer generators. The $n$ \emph{code qubits} are partitioned into $k$ \emph{data qubits}, which initially contain the desired logical state, and $n-k$ \emph{check qubits}. The latter are part of the encoded block and should not be confused with the \emph{syndrome ancillas} and \emph{flag ancillas} used for fault-tolerant syndrome extraction in Sec.~\ref{sec:synd_extract_readout}. The CPC-encoder, $U_{\mathrm{enc}}\in U(2^n)$, is constructed from two parts.

First, the encoder implements \textit{coherent} Pauli-string parity checks on the data qubits: each check correlates the two eigenspaces of a Pauli operator with the computational-basis states of a check qubit, without performing a measurement. These parity checks need not commute, and their ordering matters. The second part of the encoder consists of \emph{cross-checks}, which couple check qubits to one another. Together, these interactions are designed so that errors on the encoded state produce distinguishable check-qubit states after applying the inverse encoder (or `quantum decoder'). In particular, the cross-checks modify error propagation to enable detection and discrimination of errors on the check qubits themselves~\cite{roffe2018protecting,chancellor2023graphical}.

Initializing a code state is done by setting the data qubits to the desired logical state $\ket \psi$, and setting the check qubits to $\ket{0}^{\otimes n-k}$:
\begin{equation}
    \ket{\psi_{\mathrm{enc}}}=U_{\mathrm{enc}}\ket \psi \otimes \ket{0}^{\otimes n-k}.
\end{equation}
From this definition, the stabilizer generators of the code $\{S_i\}_i$ can be found by conjugating the Pauli $Z$ operators on the check qubits with $U_{\mathrm{enc}}$:
\begin{equation}
    S_i = U_{\mathrm{enc}} Z_i^{(\mathrm{check)}}U_{\mathrm{enc}}^\dagger, ~~~~~~~
    S_i \ket{\psi_{\mathrm{enc}} }=\ket{\psi_{\mathrm{enc}}}.
\end{equation}
The logical operators are found by conjugating $X$ and $Z$ operators on the data qubits:
\begin{equation}
\begin{split}
\overline{Z}_{j} &= U_{\mathrm{enc}}Z_j^{(\mathrm{data})}U_{\mathrm{enc}}^\dagger,   ~~~~~~~ \overline{X}_j = U_{\mathrm{enc}}X_j^{(\mathrm{data})}U_{\mathrm{enc}}^\dagger .
\end{split}
\end{equation}

\subsection{Banana code on a torus\label{sec:torus}}

In the torus form of the banana code, the code qubits are placed on a heavy-hex lattice with periodic boundary conditions in both lattice directions\footnote{The Banana code is unrelated to the heavy-hex code \cite{chamberland2020topological} in which both code qubits and syndrome ancillas are placed on the heavy-hex lattice. We discuss the placement of syndrome ancillas for banana codes in Section~\ref{sec:synd_extract_readout}.}. A heavy-hex lattice  can be described as a square array of $\ell=w\times h$  5-qubit unit cells, which we refer to as `bananas' due to  their shape (see Fig. \ref{fig:2d3x3}).  Each cell $(i,j)$ contains a chain of five qubit species denoted $a_{ij},b_{ij},...,e_{ij}$. 
Neighboring cells are connected to one another via the edges
 $a_{i,j} \leftrightarrow d_{i-1,j}, b_{i,j}\leftrightarrow e_{i,j+1}$. Finally, periodic boundary conditions are enforced by identifying  $(i,j)\sim (i \mod h, j \mod w)$. 

\begin{figure}[t]
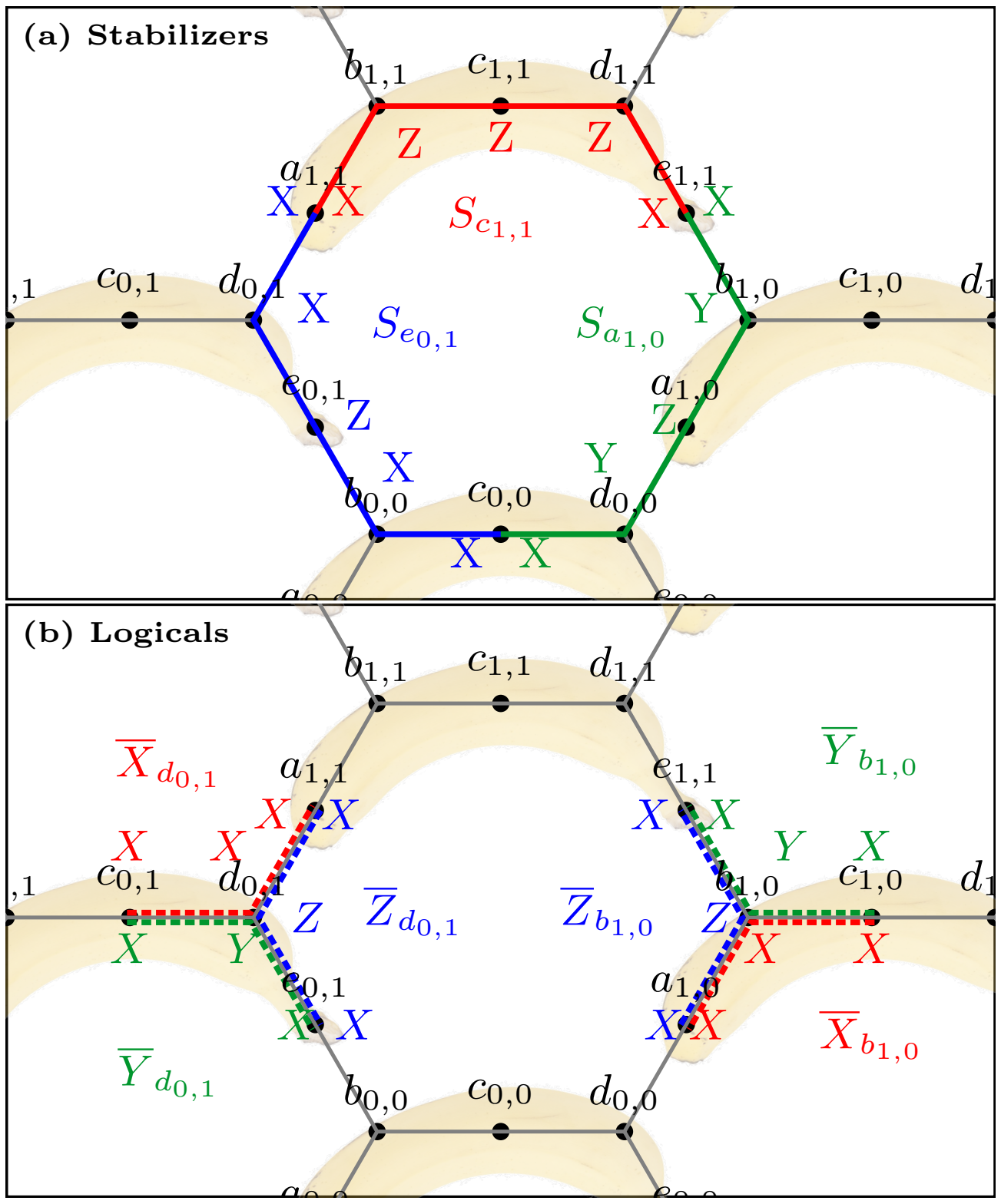
 
\centering
\begin{minipage}{\linewidth}
\centering
\centering
\vspace{0pt}
    \resizebox{\linewidth}{!}{\input{figs/banana_stabilizers2.tikz}}
\centering
\vspace{0pt}
    \resizebox{\linewidth}{!}{\input{figs/banana_logical.tikz}}
\end{minipage}
    \caption{\label{fig:Stabs_and_ops}  Illustration of the stabilizers and logical Pauli operators on a code patch. \textbf{(a)} The green, red and blue intervals show the support of stabilizers $S_a,S_c$, and $S_e$ respectively.  \textbf{(b)}  Two distinct types of logical qubits are supported around every banana, associated with the data qubits $b$ and $d$. Pauli $X,Y,Z$ on logical qubits  associated with data qubits $b_{1,0},d_{0,1}$ are marked in red green, and blue, respectively.}
\end{figure}

In the CPC construction of the code, qubits $b, d$ are  data qubits, while qubits $a,c,e$ are check qubits, leading to a code rate of $2/5$. Qubits $a,c,e$ coherently measure the Pauli  operators $YY,ZZ,XX$, respectively, on their neighboring $b,d$ data qubits. Under this measurement, $X$, $Y$, and $Z$ errors on a data qubit lead to bit-flips on neighboring pairs of decoded check qubits  $(c,a)$, $(c,e)$, and $(a,e)$, respectively. Each single-qubit data error thus produces a unique weight-two  bit-flip pattern, while cross-checks ensure unique  bit-flip patterns for check-qubit errors.

The CPC-encoder consists of the following ordered
stages (see Appendix \ref{apndx:encoder} for an explicit circuit diagram).
Within each stage, the listed gate layers are applied
in the order shown; each layer involves gates  applied in parallel over all bananas:
\begin{enumerate}
    \item
    Apply a layer of Hadamard gates to all check qubits
    $a_{i,j}$, $c_{i,j}$, and $e_{i,j}$.

    \item
    Apply the layer $CX(e_{i,j},b_{i,j-1})$, followed by 
    $CX(e_{i,j},d_{i,j})$.

    \item
    Apply the layer $CZ(c_{i,j},d_{i,j})$, followed by 
    $CZ(c_{i,j},b_{i,j})$.

    \item
    Apply the layer $CY(a_{i,j},d_{i-1,j})$, followed by
    $CY(a_{i,j},b_{i,j})$.

    \item
    Apply the cross-check layers
    $CZ(c_{i,j},e_{i,j})$,
    $CZ(c_{i,j},a_{i+1,j})$, and
    $CZ(e_{i,j},a_{i,j-1})$.

    \item
    Apply a layer of Hadamard gates to all check qubits $a_{i,j}$, $c_{i,j}$, and $e_{i,j}$.
\end{enumerate}
Here, $CP(u,v)$ denotes a controlled-$P$ gate with control $u$ and target $v$. The above encoder contains nine layers of two-qubit gates. These can be compressed for the purpose of fault-tolerant state preparation, however we use an alternative method, see Sec.~\ref{Sec: FT state prep}.

In accordance with the general CPC construction, the stabilizer generators are found by conjugating Pauli $Z$ operators on check qubits with the CPC-encoder,
\begin{equation}
    \begin{split}
    S_{a_{i,j}}&= Z_{a_{i,j}}X_{c_{i-1,j}}X_{e_{i,j+1}}Y_{b_{i,j}}Y_{d_{i-1,j}}, \\
    S_{c_{i,j}}&=Z_{c_{i,j}}X_{e_{i,j}}X_{a_{i,j}}Z_{b_{i,j}}Z_{d_{i,j}} ,\\
    S_{e_{i,j}}&=Z_{e_{i,j}}X_{a_{i+1,j}}X_{c_{i,j-1}}X_{b_{i,j-1}}X_{d_{i,j}}.
    \label{eq:stabilizers_torus}
    \end{split}
\end{equation}
  These are `dressed' versions of $Z$ operators on check qubits $a,c,e$: apart from $Z_{a_{i,j}}$, the stabilizer $S_{a_{i,j}}$ involves $Y$ operators on its neighboring $b,d$ data qubits, as well as $X$ operators on neighboring $c,e$ check qubits due to cross checks, see Fig.~\ref{fig:Stabs_and_ops}a.  The stabilizers $S_{c_{i,j}}, S_{e_{i,j}}$  have a similar structure.

A canonical generating set for logical Pauli operators is obtained by conjugating the single-qubit physical operators $X_{b_{i,j}},Z_{b_{i,j}},X_{d_{i,j}},Z_{d_{i,j}}$ with the CPC-encoder. Each logical operator can therefore be identified with a data qubit $b_{i,j}$ or $d_{i,j}$, and is localized to this qubit and its nearest neighbors (see Fig. \ref{fig:Stabs_and_ops}b):
\begin{equation}
    \begin{split}
\overline{X}_{b_{i,j}}&=X_{b_{i,j}}X_{a_{i,j}}X_{c_{i,j}}\\
\overline{Z}_{b_{i,j}}&=Z_{b_{i,j}}X_{a_{i,j}}X_{e_{i,j+1}}\\
\overline{X}_{d_{i,j}}&=X_{d_{i,j}}X_{c_{i,j}}X_{a_{i+1,j}}\\
\overline{Z}_{d_{i,j}}&=Z_{d_{i,j}}X_{e_{i,j}}X_{a_{i+1,j}}.       
    \end{split}
    \label{eq:logicalXZ}
\end{equation}
These weight-three logical operators give \(d \le 3\).

\begin{proposition}\label{clm:distance3} For a torus with $\ell=w\times h$ unit cells, and $w,h\ge2$, the code distance is $3$. Thus, the code parameters are $[\![n,k,d]\!]=[\![5\ell,2\ell,3]\!], \ (\ell\geq 4)$. 
\end{proposition}
A graphical  proof is given in Appendix \ref{apndx:distance3}. The constraints $w,h\geq 2$ arise from syndrome ambiguities: when the code is too small, distinct errors produce identical syndromes.

\subsection{Local error correction \label{Sec: local EC}}
Although the code distance remains 3 as the number $\ell$ of bananas grows, errors of arbitrary weight can still be corrected  as long as they are sufficiently `separated', due to the local structure of the code. 

\begin{figure}[t] 
\centering
\includegraphics[width=\linewidth]{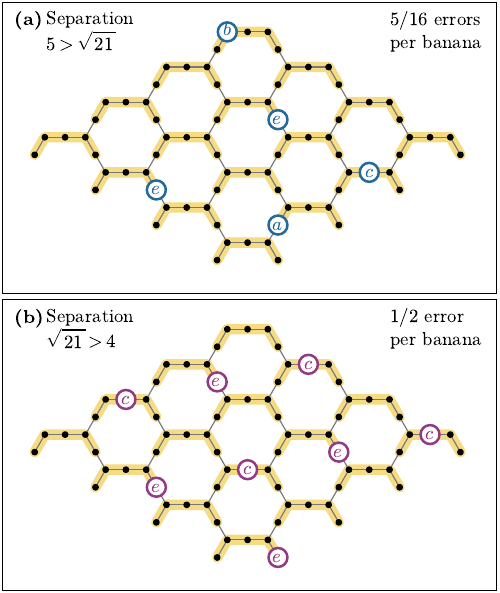}
    \caption{Correctable separated-error patterns on a  $4\times4$ toric Banana code (periodic boundary conditions are implicit). Circled sites may carry
    arbitrary single-qubit Pauli errors; letters identify qubit
    species.
    \textbf{(a)} Five errors with minimum separation $r=5$,
    giving $5/16$ errors per banana.
    Proposition~\ref{prop:local-correction} guarantees
    recovery by local syndrome components and uniqueness among
    all minimum-weight errors with the same syndrome.
    \textbf{(b)} Eight errors with minimum separation
    $\sqrt{21}>4$, giving $1/2$ error per banana.
    A stronger local decoder  can recover such
    error patterns, but uniqueness among all minimum-weight
    errors for a given syndrome is not guaranteed. }
    \label{fig:local-correction}
\end{figure}

To fix a distance measure, we consider the embedding of the heavy-hex graph shown in Fig.~\ref{fig:2d3x3}, with nearest-neighbor
qubit spacing one, and use the (shortest periodic) Euclidean distance on the flat torus to measure the distance between qubits. As an example, the Euclidean distance between qubits $a$ and $e$ in the same banana is 3, as opposed to the corresponding heavy-hex graph distance of 4. A Pauli error is then said to be \emph{$r$-separated} if every pair of
distinct qubits in its support are at a distance $\geq r$ from one another, see Fig.~\ref{fig:local-correction} for examples.
We denote by $\mathcal E_r$ the set of $r$-separated errors, including the identity
and all single-qubit Paulis.  

\begin{definition}[$r$-separated weight and local distance]
\label{def:local-distance}
For a Pauli operator $P$ (modulo global phase), define its $r$-separated weight by
\begin{align}
   \mathrm{wt}_r (P)=\min\bigl\{m\geq 0:P=E_1\cdots E_m,\quad
E_j\in\mathcal E_r\bigr\}.
\end{align}
For a stabilizer group
$\mathcal S$, define the $r$-separated local distance
\begin{align}
    d_r=\min_{P\in\mathcal N(\mathcal S)\setminus\mathcal S}\mathrm{wt}_r(P), \label{Eq: d_r}
\end{align}
where $\mathcal N(\mathcal S)$ is the normalizer of $\mathcal S$.\footnote{Eq.~\eqref{Eq: d_r} can be viewed as a special case
of the definition of distance for general error models given in Ref.~\cite{knill2000general}, with $\mathcal J_1=\operatorname{Span}(\mathcal E_r)$ as their space of elementary errors. However, our definition is motivated by the local structure of Banana codes, rather than a noise model in which $r$-separated errors are elementary. Proposition \ref{prop:local-correction} accounts for this distinction, relating $\mathcal E_r$ to standard minimum-weight decoding. }
\end{definition}

With the convention that $\mathcal E_\infty$ contains only
the identity and single-qubit Paulis, we have that $\mathrm{wt}_\infty=\mathrm{wt}$ and $d_\infty=d$
coincide with the ordinary Pauli weight and code distance.  While the ordinary distance $d$ counts the number of single-qubit errors needed to generate a non-trivial logical operator, 
the local distance $d_r$ counts the required number of $r$-separated errors. 

\begin{proposition}[Local correction for Banana codes]
\label{prop:local-correction}
For the toric Banana code with $w,h\ge2$,
every error $E\in\mathcal E_{r}$, with
$r>\sqrt{21}\approx4.58$, can be recovered from the local connected components of its syndrome $s_E$.
Moreover, $E$ is the unique minimum-weight Pauli error
with (global) syndrome $s_E$. In particular, for separation $r> \sqrt{21}$, the local distance is $d_r=3$.
\end{proposition}

The proof is given in Appendix~\ref{apndx:local-distance}.  To form the above connected components of $s_E$, we connect two violated syndrome bits
when the corresponding stabilizer generators share a physical qubit.
For separation $r> \sqrt{21}$ (as in Fig.~\ref{fig:local-correction}(a)), we find that each connected
component is the syndrome of a unique single-qubit error,
which can be identified via a small lookup table. 

Appendix \ref{apndx:local-distance} obtains additional weaker guarantees for smaller separations. In particular, we find that  $d_r=3$ is maintained as long as $r>4$ (as in Fig.~\ref{fig:local-correction}(b)), but not at smaller separations. Accordingly, we can define a more involved local decoder that returns a unique $>4$-separated error for a given syndrome whenever it exists, reporting failure otherwise. The recovered error is still guaranteed to have minimum weight for its syndrome, but additional logically inequivalent minimum-weight solutions can occur.  

We stress that Proposition \ref{prop:local-correction} and its extensions relate two distinct notions of weight: $\mathrm{wt}_r$, which appears due to the local structure of Banana codes, and the standard weight $\mathrm{wt}$, which is relevant in the context of tensor-product (and more generally, local stochastic) noise models, where error probabilities decay exponentially with weight. Indeed, the operational significance of local error correction is that, under such noise models with error-rate $p$, local decoding gives 
\begin{align}
    p_{\mathrm{L}}^{(q)}\le Cp^2,\label{p_l bound}
\end{align}
where $p_{\mathrm{L}}^{(q)}$ is the marginal probability of a logical error on a specified logical qubit
$q$, with $C$ independent of the code
size $\ell$. This includes correlated errors involving $q$ and all other logical qubits,  which quickly decay as a function of the number of participating logical qubits. Note that $p_{\mathrm{L}}^{(q)}$ is not simply the global logical error probability divided by the
number of logical qubits. The bound in Eq.~\eqref{p_l bound} is obtained in Appendix~\ref{apndx:local-error-bound}, and relies on the locality of both stabilizers and logical operators. Appendix~\ref{apndx:circuit-locality} generalizes this
discussion from code-capacity errors to circuit faults
and applies it to the (locally) planar syndrome-extraction circuit
of Sec.~\ref{sec:synd_extract_readout}. In Sec.~\ref{sec:results} we further study the structure of logical errors in Banana syndrome-extraction circuits.

\subsection{Banana code on a plane\label{sec:planar}}
The periodic boundary conditions of the toric form obstruct a direct implementation on hardware with  planar connectivity. We therefore introduce a simple construction for a planar form of the code, obtained by essentially cutting the torus to a rectangle, at the cost of discarding  logical  qubits near the  cut. Since the logical operators of the banana code are highly localized, the number of discarded logical qubits scales like the boundary, i.e.,  $O(h+w)$.

Let  $S=\{S_{a_{i,j}}, S_{c_{i,j}},S_{e_{i,j}}\}_{i,j}$ be the set of stabilizer generators of the toric form. We cut the torus along two non-contractible paths to obtain a planar  rectangle. Let $S_\mathrm{uncut}\subseteq S$ be the set of stabilizer generators that do not cross either cut, and  let $S_{\mathrm{frag}}$ be the set of Pauli operators obtained by splitting the remaining generators along the cuts. The new planar code is defined by a stabilizer group
generated by $S'\subseteq S_{\mathrm{frag}}\cup
S_{\mathrm{uncut}}$, subject to commutativity and
$-I\notin\langle S'\rangle$.

This construction may reduce the protection of some of the
original logical degrees of freedom, and some of their logical
Pauli operators may no longer commute with the new stabilizers.
We therefore retain only those logical qubits whose operators
remain valid and protected under the new syndrome measurements. The remaining encoded degrees of freedom are treated as gauge qubits, so that the retained logical qubits form a protected subsystem code of distance three.

To identify the retained logical operators, let $D$ be the set of all Pauli operators of weight at most two that commute with every element of $S'$. Such operators are undetectable by the syndrome measurements. An original logical qubit $q$ is retained if both $\overline X_q$ and $\overline Z_q$ commute with every element of $S'$ and every operator in $D$. Equivalently, they remain valid logical operators of the new code, and no undetectable operator of
weight at most two acts nontrivially on the retained logical qubit.

Appendix \ref{apndx:planar} describes  a specific cut applied to codes of $w\times w$ bananas on a torus. A simple extrapolation suggests  that the planar code rate drops from $2/5$ to
\begin{align}
    \frac{k}{n}=\frac{2w^2-6w+4}{5w^2}.
\end{align}
For example, $w=10$ yields 500 code qubits and
144 retained protected logical qubits, giving a rate
of $0.288$, down from $0.4$.

\subsection{Banana code on a  strip or  M\"obius strip}

\begin{figure} [!htbp]

    \hspace{-15mm}
    \begin{minipage}{0.3\linewidth}
    \vspace{0pt}
    \resizebox{1.5\linewidth}{!}{%
            \begin{tikzpicture} [scale=0.8]
        \clip (-1.5,-0.7) rectangle (5.5,5.8);
    
        \foreach \x in {0} {  
            \foreach \y in {0,1,2} {

                    \fill ($(3*\x-0*\y+2,1.7320*\x+1.7320*\y) +(0*60+30:1.732)$)  circle (2pt);
                    \fill ($(3*\x-0*\y+2,1.7320*\x+1.7320*\y) +(60:2)$)  circle (2pt);
                    \fill ($(3*\x-0*\y+2,1.7320*\x+1.7320*\y) +(1*60+30:1.732)$)  circle (2pt);
                    \fill ($(3*\x-0*\y+2,1.7320*\x+1.7320*\y) +(2*60:2)$) circle (2pt);
                    \fill ($(3*\x-0*\y+2,1.7320*\x+1.7320*\y) +(2*60+30:1.732)$) circle (2pt);       
                    
                    \draw[thick, color = gray] ($(3*\x-0*\y+2,1.7320*\x+1.7320*\y) +(0*60:1)$) --
                                 ($(3*\x-0*\y+2,1.7320*\x+1.7320*\y) +(0*60+30:1.732)$) --
                                 ($(3*\x-0*\y+2,1.7320*\x+1.7320*\y) +(60:2)$)  --
                                 ($(3*\x-0*\y+2,1.7320*\x+1.7320*\y) +(1*60+30:1.732)$) --
                                 ($(3*\x-0*\y+2,1.7320*\x+1.7320*\y) +(2*60:2)$)  --
                                 ($(3*\x-0*\y+2,1.7320*\x+1.7320*\y) +(2*60+30:1.732)$) --
                                 ($(3*\x-0*\y+2,1.7320*\x+1.7320*\y) +(3*60:1)$);

            }
        }
        \foreach \x in {0} {  
            \foreach \y in {0,2} {
                \begin{scope} [xscale=1]
                    \node at ($(0.3+3*\x-0*\y+2,1.7320*\x+1.7320*\y+0.3) +((30:1.732)$)  {$e_{\x,\y}$};
                    \node at ($(0.3+3*\x-0*\y+2,1.7320*\x+1.7320*\y+0.3) +(60:2)$)  {$d_{\x,\y}$};
                    \node at ($(3*\x-0*\y+2,1.7320*\x+1.7320*\y+0.3) +(90:1.732)$)  {$c_{\x,\y}$};
                    \node at ($(-0.5+3*\x-0*\y+2,1.7320*\x+1.7320*\y+0.3) +(120:2)$)  {$b_{\x,\y}$};
                    \node at ($(-0.3+3*\x-0*\y+2,1.7320*\x+1.7320*\y+0.3) +(150:1.732)$)  {$a_{\x,\y}$};
                \end{scope}
                
            }
            \foreach \y in {1} {
                \begin{scope} [xscale=-1]
                    \node at ($(0.3+3*\x-0*\y-2,1.7320*\x+1.7320*\y+0.3) +((30:1.732)$)  {$e_{\x,\y}$};
                    \node at ($(0.5+3*\x-0*\y-2,1.7320*\x+1.7320*\y+0.3) +(60:2)$)  {$d_{\x,\y}$};
                    \node at ($(3*\x-0*\y-2,1.7320*\x+1.7320*\y+0.3) +(90:1.732)$)  {$c_{\x,\y}$};
                    \node at ($(-0.7+3*\x-0*\y-2,1.7320*\x+1.7320*\y+0.3) +(120:2)$)  {$b_{\x,\y}$};
                    \node at ($(-0.5+3*\x-0*\y-2,1.7320*\x+1.7320*\y+0.3) +(150:1.732)$)  {$a_{\x,\y}$};
                \end{scope}
                
            }
        }

\coordinate (C0) at (2,0);
\coordinate (C1) at (2,1.7320);
\coordinate (C2) at (2,3.4640);

\draw[very thick, red]
    ($(C1)+(30:1.732)$) --
    ($(C1)+(60:2)$) --
    ($(C1)+(90:1.732)$) --
    ($(C1)+(120:2)$) --
    ($(C1)+(150:1.732)$);

\draw[very thick, blue,  transform canvas={xshift=-0.4mm}]
    ($(C0)+(90:1.732)$) --     
    ($(C1)+(180:1)$) --
    ($(C1)+(150:1.732)$) --
    ($(C1)+(120:2)$) --
    ($(C2)+(150:1.732)$);

\draw[very thick, green,   transform canvas={xshift=0.4mm}]
    ($(C2)+(30:1.732)$) --
    ($(C1)+(60:2)$) --
    ($(C1)+(30:1.732)$) --
    ($(C1)+(0:1)$) --
    ($(C0)+(90:1.732)$);
        
        \draw[<->, dotted, bend right=100, looseness=2, arrows={Stealth[scale=1]-Stealth[scale=1]}] (1,0) to (3,5.2);
        \draw[<->, dotted, bend right=-100, looseness=2, arrows={Stealth[scale=1]-Stealth[scale=1]}] (3,0) to (1,5.2);

    \end{tikzpicture}
    }
    \end{minipage}
    \hspace{8mm}
    \begin{minipage}{0.45\linewidth}
    \resizebox{1.5\linewidth}{!}{%
                \begin{tikzpicture} [scale=0.7]
        \clip (-6.5,-0.5) rectangle (5.5,6);
        
        \foreach \x in {0} {  
            \foreach \y in {0,1,2} {

                \fill ($(3*\x-3*\y+2,1.7320*\x+1.7320*\y) +(0*60+30:1.732)$)  circle (2pt);
                \fill ($(3*\x-3*\y+2,1.7320*\x+1.7320*\y) +(60:2)$)  circle (2pt);
                \fill ($(3*\x-3*\y+2,1.7320*\x+1.7320*\y) +(1*60+30:1.732)$)  circle (2pt);
                \fill ($(3*\x-3*\y+2,1.7320*\x+1.7320*\y) +(2*60:2)$) circle (2pt);
                \fill ($(3*\x-3*\y+2,1.7320*\x+1.7320*\y) +(2*60+30:1.732)$) circle (2pt);       
                
                \draw[thick, color = gray] ($(3*\x-3*\y+2,1.7320*\x+1.7320*\y) +(0*60:2)$) --
                             ($(3*\x-3*\y+2,1.7320*\x+1.7320*\y) +(0*60+30:1.732)$) --
                             ($(3*\x-3*\y+2,1.7320*\x+1.7320*\y) +(60:2)$)  --
                             ($(3*\x-3*\y+2,1.7320*\x+1.7320*\y) +(1*60+30:1.732)$) --
                             ($(3*\x-3*\y+2,1.7320*\x+1.7320*\y) +(2*60:2)$)  --
                             ($(3*\x-3*\y+2,1.7320*\x+1.7320*\y) +(2*60+30:1.732)$) --
                             ($(3*\x-3*\y+2,1.7320*\x+1.7320*\y) +(3*60:2)$);

            }
        }

        \foreach \x in {0} {  
            \foreach \y in {1} {              
                \draw[very thick, color = red] 
                             ($(3*\x-3*\y+2,1.7320*\x+1.7320*\y) +(0*60+30:1.732)$) --
                             ($(3*\x-3*\y+2,1.7320*\x+1.7320*\y) +(60:2)$)  --
                             ($(3*\x-3*\y+2,1.7320*\x+1.7320*\y) +(1*60+30:1.732)$) --
                             ($(3*\x-3*\y+2,1.7320*\x+1.7320*\y) +(2*60:2)$) --
                             ($(3*\x-3*\y+2,1.7320*\x+1.7320*\y) +(2*60+30:1.732)$) ;

            }
        }

        \foreach \x in {0} {  
            \foreach \y in {2} {              
                \draw[very thick, color = green] ($(3*\x-3*\y+2,1.7320*\x+1.7320*\y) +(0*60:2)$) --
                             ($(3*\x-3*\y+2,1.7320*\x+1.7320*\y) +(0*60+30:1.732)$) ;

            }
        }

        \foreach \x in {0} {  
            \foreach \y in {0} {              
                \draw[very thick, color = green] 
                             ($(3*\x-3*\y+2,1.7320*\x+1.7320*\y) +(60:2)$)  --
                             ($(3*\x-3*\y+2,1.7320*\x+1.7320*\y) +(1*60+30:1.732)$);

            }
        }

        \foreach \x in {0} {  
            \foreach \y in {1} {              
                \draw[very thick, color = green, xshift=-0.5mm] 
                             ($(3*\x-3*\y+2,1.7320*\x+1.7320*\y) +(2*60:2)$)  --
                             ($(3*\x-3*\y+2,1.7320*\x+1.7320*\y) +(2*60+30:1.732)$) --
                             ($(3*\x-3*\y+2,1.7320*\x+1.7320*\y) +(3*60:2)$);

            }
        }

        \foreach \x in {0} {  
            \foreach \y in {0} {              
                \draw[very thick, color = blue] 
                             ($(3*\x-3*\y+2,1.7320*\x+1.7320*\y) +(1*60+30:1.732)$) --
                             ($(3*\x-3*\y+2,1.7320*\x+1.7320*\y) +(2*60:2)$);  

            }
        }

        \foreach \x in {0} {  
            \foreach \y in {1} {              
                \draw[very thick, color = blue,yshift=0.5mm,xshift=0.5mm] ($(3*\x-3*\y+2,1.7320*\x+1.7320*\y) +(0*60:2)$) --
                             ($(3*\x-3*\y+2,1.7320*\x+1.7320*\y) +(0*60+30:1.732)$) --
                             ($(3*\x-3*\y+2,1.7320*\x+1.7320*\y) +(60:2)$);

            }
        }

        \foreach \x in {0} {  
            \foreach \y in {2} {                
                \draw[very thick, color = blue] 
                             ($(3*\x-3*\y+2,1.7320*\x+1.7320*\y) +(2*60+30:1.732)$) --
                             ($(3*\x-3*\y+2,1.7320*\x+1.7320*\y) +(3*60:2)$);

            }
        }

        \foreach \x in {0} {  
            \foreach \y in {0,1,2} {
                \node at ($(3*\x-3*\y+2,1.7320*\x+1.7320*\y+0.3) +(0*60+30:1.732)$)  {$e_{\x,\y}$};
                \node at ($(3*\x-3*\y+2,1.7320*\x+1.7320*\y+0.3) +(60:2)$)  {$d_{\x,\y}$};
                \node at ($(3*\x-3*\y+2,1.7320*\x+1.7320*\y+0.3) +(1*60+30:1.732)$)  {$c_{\x,\y}$};
                \node at ($(3*\x-3*\y+2,1.7320*\x+1.7320*\y+0.3) +(2*60:2)$)  {$b_{\x,\y}$};
                \node at ($(3*\x-3*\y+2,1.7320*\x+1.7320*\y+0.3) +(2*60+30:1.732)$)  {$a_{\x,\y}$};
            }
        }
        \draw[<->, dotted, bend left=70, looseness=2, arrows={Stealth[scale=1]-Stealth[scale=1]}] (0,0) to (-3,5.2);
        \draw[<->, dotted, bend right=20,arrows={Stealth[scale=1]-Stealth[scale=1]}] (-3,1.7320) to (3,1.732);
        \draw[<->, dotted, bend right=20,arrows={Stealth[scale=1]-Stealth[scale=1]}] (-3*2,1.7320*2) to (0,1.7320*2);
        \draw[<->, dotted, bend right=50,arrows={Stealth[scale=1]-Stealth[scale=1]}] (4,0) to (-5,5.2);

    \end{tikzpicture}    
    }
    \end{minipage}
    
    \caption{Qubit layouts for the $\ell=3$ Banana code on the M\"obius strip, with parameters $[\![15,6,3]\!]$.  \textbf{Left:} Explicit M\"obius strip layout, where  green, red and blue indicate the support of stabilizers $S_a,S_c$, and $S_e$, respectively. \textbf{Right:} The strip layout is obtained by  twisting the boundary conditions of a $1\times 3$ torus, and then rearranging qubit positions by twisting individual bananas. \label{fig:1d1x3}}
\end{figure}
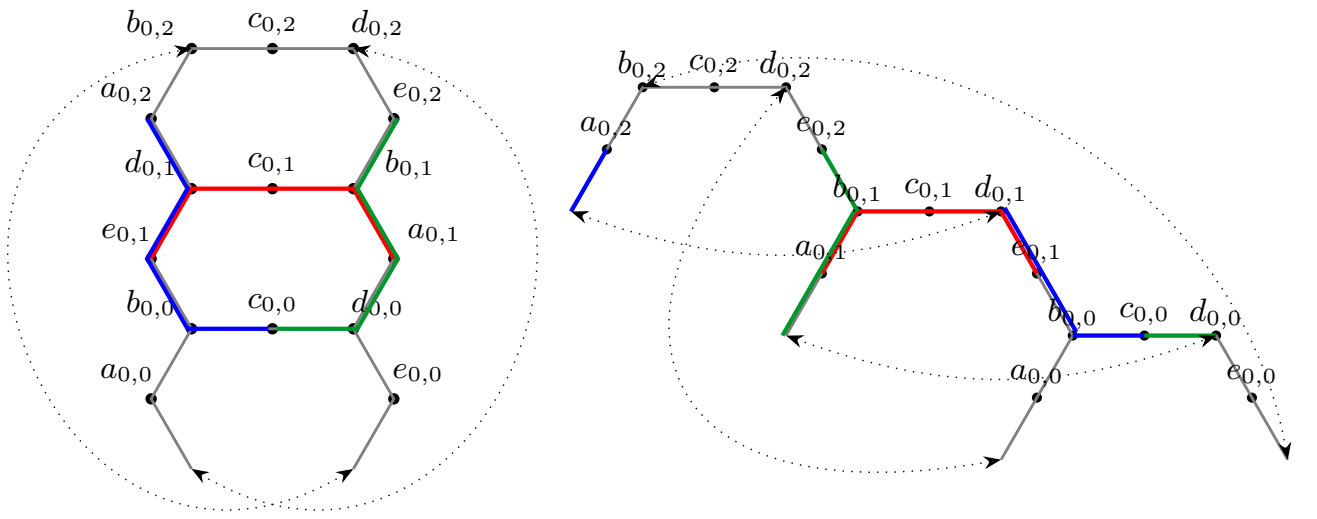

We introduce a strip form variant of the banana code, where qubits are embedded on a $\ell=1\times w$ heavy-square lattice with $\ell=w$ unit cells,  illustrated in Fig.~\ref{fig:1d1x3}.  
In strip form,  $w\ge3$ is enough to yield a distance-3 code. The construction challenge is that stabilizers $S_{q_{0,j}}$ in the torus form (Eq.~\eqref{eq:stabilizers_torus}) have support on qubits in bananas $(\pm 1, j')$, which do not exist in a $1\times w$ lattice. To connect the loose ends,  we identify the following $a,c,d$ qubits, fixing their first index to 0,
\begin{equation}
\begin{split}
d_{-1,j}&\sim d_{0,j-1~\mathrm{mod}~w}
\\
a_{1,j}&\sim a_{0,j+1~\mathrm{mod}~w}
\\
c_{-1,j}&\sim c_{0,j-1~\mathrm{mod}~w}.
\end{split}
\label{eq:strip_symmetry}
\end{equation}

 Topologically, this identification produces a M\"obius strip when $w$ is odd (see Fig.~\ref{fig:1d1x3}), while for even $w$ it produces an untwisted strip.

Applying Eq.~\eqref{eq:strip_symmetry} to the torus stabilizers defined in Eq.~\eqref{eq:stabilizers_torus} yields the following strip stabilizers, illustrated in  Fig. \ref{fig:1d1x3}: 

\begin{equation}
\begin{split}
S_{a_{0,j}}&=Z_{a_{0,j}} X_{c_{0,j-1}} X_{e_{0,j+1}} Y_{b_{0,j}} Y_{d_{0,j-1}}\\
S_{c_{0,j}}&=Z_{c_{0,j}} X_{e_{0,j}} X_{a_{0,j}} Z_{b_{0,j}} Z_{d_{0,j}}\\
S_{e_{0,j}}&=Z_{e_{0,j}} X_{a_{0,j+1}} X_{c_{0,j-1}} X_{b_{0,j-1}} X_{d_{0,j}}
\end{split}
\end{equation}

Similarly, logical Pauli operators on $\overline{b}_{i,j}, \overline{d}_{i,j}$ defined in Eq.~\eqref{eq:logicalXZ} are modified by Eq.~\eqref{eq:strip_symmetry}, and keep the property that they depend on ${b}_{i,j}, {d}_{i,j}$ and their nearest neighbors in the lattice.

\section{Fault-tolerant implementation\label{sec:synd_extract_readout}}

In this section we provide fault-tolerant syndrome-extraction circuits suited for two different  regimes. The \textit{planar extraction circuit} prioritizes planar nearest-neighbor connectivity, at the cost of a lower net rate.  The \textit{thickness-2 extraction circuit} prioritizes net rate at the cost of additional connectivity.

We present  both syndrome-extraction circuits for Banana codes on tori. As described in Sec.~\ref{sec:planar}, the planar code is obtained by cutting the torus while preserving the bulk stabilizers and retaining boundary fragments of cut stabilizers. Hence, any toric connectivity graph sufficient for extracting the bulk stabilizers induces a planar connectivity graph after the cut. The remaining boundary stabilizer fragments are supported near the boundary and do not introduce non-planar connections.

We additionally describe a destructive logical readout procedure with local single-error detection: any single output error causing a logical  $\overline X$  error is detected and invalidates a subset of $\overline{Z}$ measurements.

\subsection{Prioritizing local planarity}

\begin{figure}[t]
  \centering
  \input{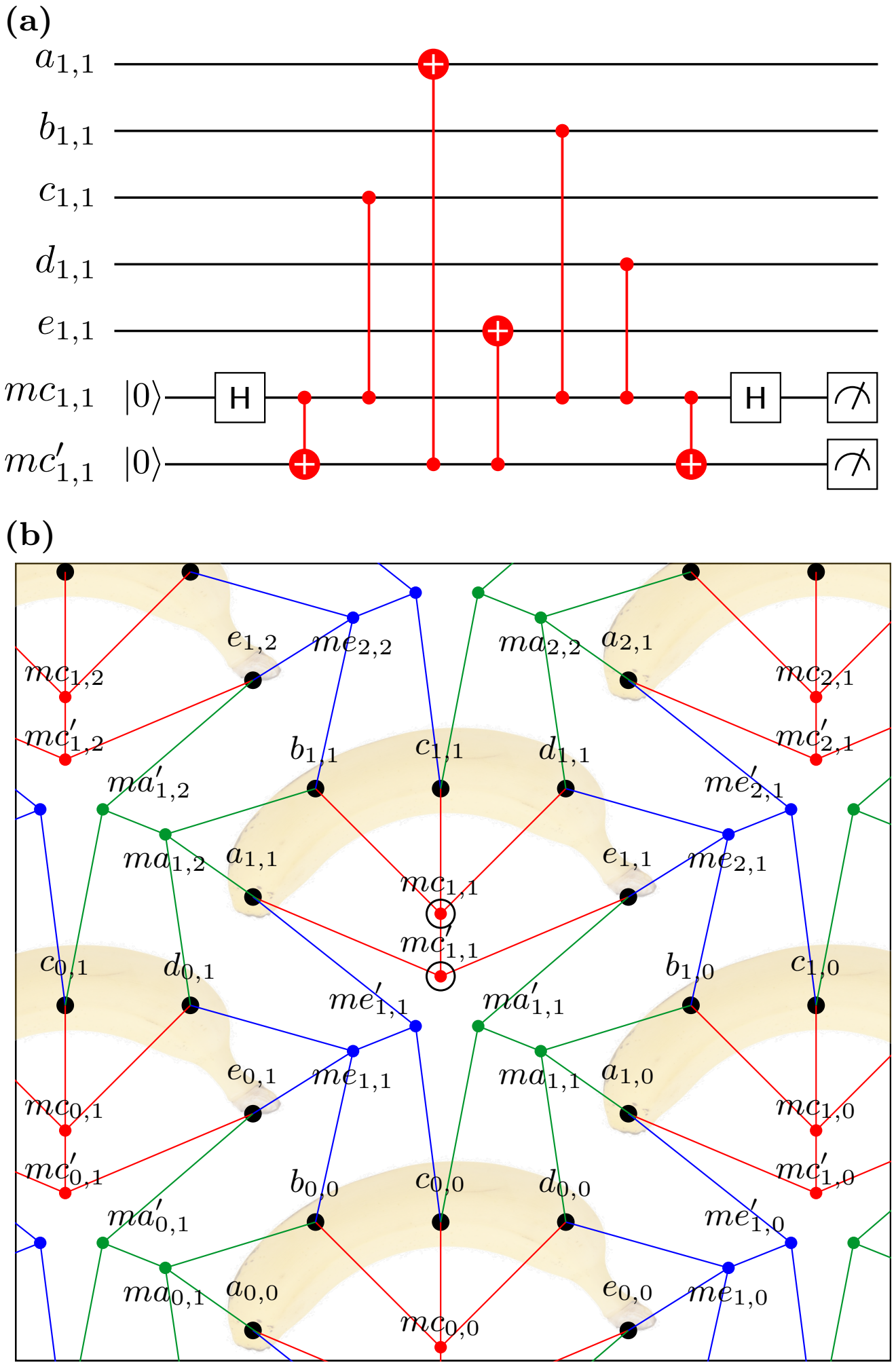}
  \caption{Planar syndrome extraction. (a) Fault-tolerant measurement of a single stabilizer, $S_{c_{1,1}}=X_{a_{1,1}}Z_{b_{1,1}}Z_{c_{1,1}}Z_{d_{1,1}}X_{e_{1,1}}$, using a syndrome ancilla $mc_{1,1}$ and a flag-bridge ancilla $mc'_{1,1}$.
  (b) Bulk interaction graph for measuring all stabilizers. Black dots
  denote code qubits; green, red, and blue couplings correspond to checks of
  type $S_a$, $S_c$, and $S_e$, respectively. Rings mark the ancilla qubits shown in Panel (a).}
\label{fig:planar_syndrome_extraction}
\end{figure}

For each of the $3\ell$ stabilizer generators, we introduce a syndrome
ancilla and a flag-bridge ancilla~\cite{lao2020fault}. A flag ancilla
detects hook errors, which arise when a fault on a syndrome ancilla
propagates through subsequent gates to several code
qubits~\cite{chao2018quantum}. In the flag-bridge construction, the flag
ancilla also participates in measuring the stabilizer, allowing the two
ancillas to share the couplings to its five code qubits, reducing the required connectivity.

For the stabilizers $S_{a_{i,j}}$, $S_{c_{i,j}}$, and $S_{e_{i,j}}$, we
denote the syndrome ancillas by $ma_{i,j}$, $mc_{i,j}$, and $me_{i,j}$,
and the corresponding flag-bridge ancillas by $ma'_{i,j}$, $mc'_{i,j}$,
and $me'_{i,j}$. Figure~\ref{fig:planar_syndrome_extraction}(a) shows the
measurement of a single stabilizer using the flag-bridge ancilla. The two ancillas are prepared in a Bell
state and each interacts with a subset of the five code qubits on which the stabilizer is supported. The ancillas are then disentangled before readout. A careful gate ordering allows
hook errors from a single fault to be recovered using the syndrome and
flag outcomes. 

The full syndrome-extraction circuit,
using just eight two-qubit gate layers  to measure all stabilizers in parallel, is given in Appendix \ref{apndx:parallelized_circuits}. Figure~\ref{fig:planar_syndrome_extraction}(b) shows the (bulk) interaction graph for this circuit. All two-qubit gates act on adjacent qubits
in a locally planar layout, with average qubit degree
$36/11\approx3.27$ and maximum degree $4$. The price for local planarity is the reduction of net rate relative to the code rate: with $5\ell$ code qubits, $3\ell$ syndrome ancillas and $3\ell$ flag-bridge ancillas, the net rate  is $2/11\approx 18.2\%$.

\begin{figure}[t]
  \centering
  \input{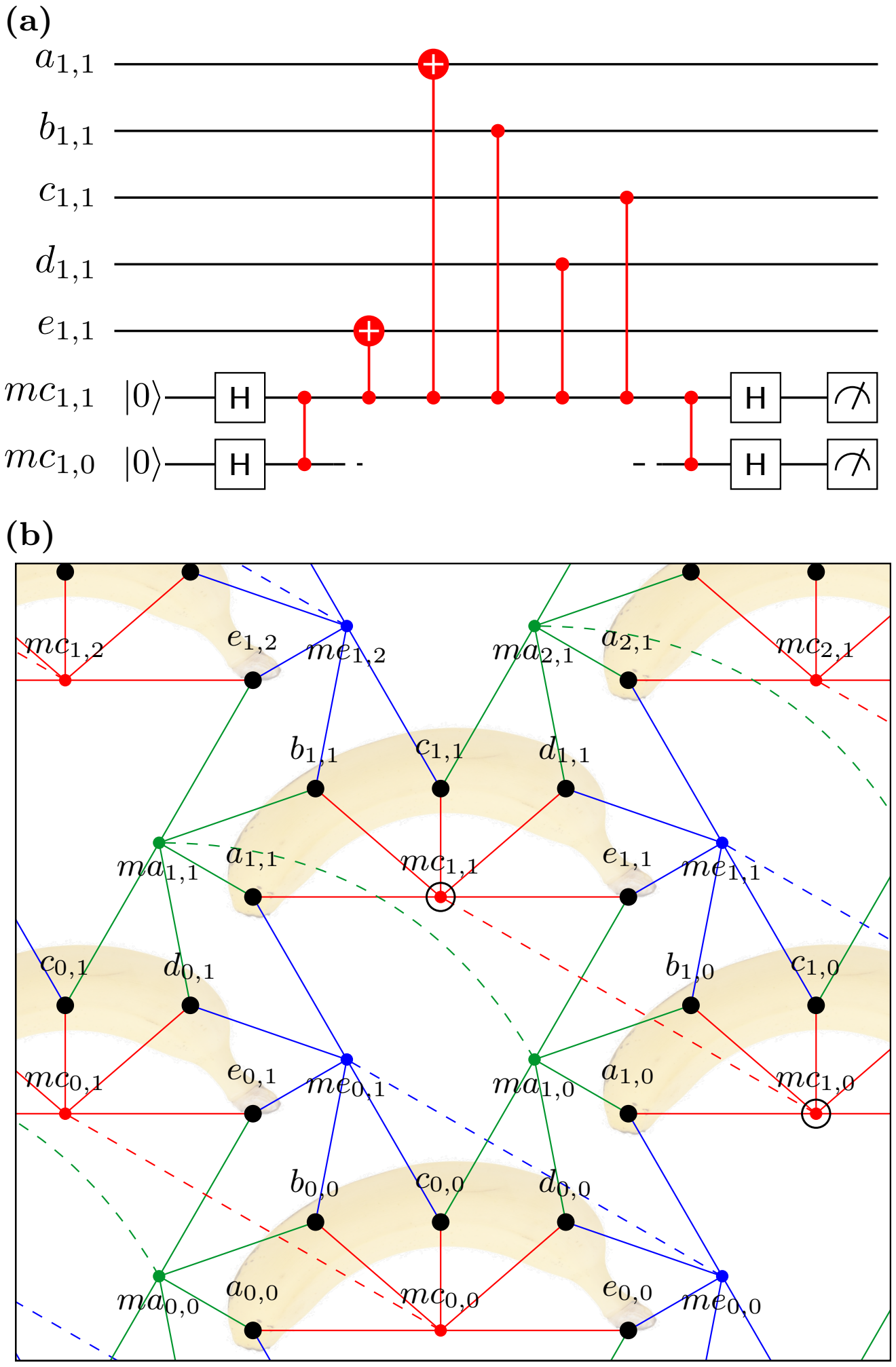}
  \caption{Thickness-2 syndrome extraction. (a) Fault-tolerant measurement of $S_{c_{1,1}}$ using a syndrome ancilla $mc_{1,1}$ and a mutual-flag ancilla $mc_{1,0}$. The break in the lower wire omits the five gates
  by which $mc_{1,0}$ measures $S_{c_{1,0}}$ in parallel.
  (b) Bulk interaction graph for measuring all stabilizers.
  Solid edges couple syndrome ancillas to code qubits. Dashed edges couple
  syndrome ancillas that serve as mutual flags. The edges within each of these sets are non-crossing, establishing a thickness-2 interaction graph. Rings mark the pair
  $mc_{1,1}$ and $mc_{1,0}$ shown in Panel (a).}
\label{fig:thickness2_syndrome_extraction}
\end{figure}

\subsection{Prioritizing net rate}

To increase the net rate, we use the syndrome ancillas of neighboring
stabilizers for mutual flagging~\cite{reichardt2021fault}. Consider an
$h\times w$ torus with $\ell=hw$ and even  $h,w\geq4$. We assign one
syndrome ancilla to each stabilizer and pair ancillas of the same type
in adjacent cells according to
\begin{equation}
    mq_{i,2j}\longleftrightarrow mq_{i,2j+1},
    \qquad q\in\{a,c,e\},
    \label{eq:local-flag-pairing}
\end{equation}
see Fig.~\ref{fig:thickness2_syndrome_extraction}(b). With $5\ell$ code qubits and only $3\ell$ syndrome ancillas, we obtain a net rate of $2/8=1/4$. Each code qubit couples to three syndrome ancillas, and each
syndrome ancilla couples to five code qubits and its mutual-flag syndrome ancilla. The
average qubit degree is therefore $33/8\approx4.13$, and the maximum
degree is $6$. The code-ancilla couplings and the ancilla-pair couplings (full and dashed lines in Fig.~\ref{fig:thickness2_syndrome_extraction}(b))
form two locally planar sets, establishing a thickness-2 interaction graph.

 As shown in Fig.~\ref{fig:thickness2_syndrome_extraction}(a), at the beginning of each stabilizer measurement round, all syndrome ancillas are prepared in
$|+\rangle$, and a CZ gate is applied to each pair. Each ancilla then
measures its stabilizer through five layers of controlled-Pauli gates.
A second CZ gate is applied to each pair before the ancillas are
measured in the $X$ basis. The two stabilizers in a pair have disjoint
supports, such that a single fault on a code qubit cannot flip both checks. In the absence of hook errors, the pairing gates cancel and each
ancilla yields its own stabilizer outcome. An $X$ or $Y$ error on one
ancilla during the controlled-Pauli gates can propagate to code qubits
and, through the final CZ gate, flip the outcome of its partner. 

A hook error on ancilla $q_{i,2j}$ can therefore flip the outcome of its partner $q_{i,2j+1}$ in the current round. In the next round, assuming no further faults, $q_{i,2j+1}$ returns to its expected outcome, while checks that anticommute with the propagated data error report flipped outcomes. A decoder can use this two-round pattern as evidence of a hook error on $q_{i,2j}$. Importantly, disjoint stabilizer supports and mutual flagging alone do not guarantee 1-fault-tolerance, which also depends on the ordering of  controlled-Pauli gates. For the full proposed
schedule, including seven two-qubit gate
layers per round  (see Appendix \ref{apndx:parallelized_circuits}), we verify that all single-fault mechanisms are either logically harmless or distinguishable by their syndrome histories.

For layouts in which some syndrome ancillas remain unpaired, a possible extension is to give each of them a dedicated flag qubit.

\subsection{One-shot logical readout with local error detection}
Standard methods for 1-FT measurement of logical qubits~\cite{shor1996fault,preskill1998reliable} can be implemented for this code, e.g., by repeatedly performing a coherent measurement of the logical observable, followed by a  code cycle, and taking a majority vote over the outcomes. However, if the requirement is relaxed to detecting single errors without performing correction, a significantly more efficient scheme becomes possible. By measuring the physical qubits in the basis $X_a, Z_b, Z_c, Z_d, X_e$ one  measures   the logical $Z$ operators \begin{align}
  \overline Z_{b_{i,j}} &= X_{a_{i,j}} Z_{b_{i,j}} X_{e_{i,j+1}}, \\
  \overline Z_{d_{i,j}} &= X_{e_{i,j}} Z_{d_{i,j}} X_{a_{i+1,j}},
\end{align}
 as well as one stabilizer per banana,\footnote{Given the two logical outcomes and the stabilizer outcome, the remaining two bits per banana are uniformly random.}
\begin{equation}
  S_{c_{i,j}} =
  X_{a_{i,j}} Z_{b_{i,j}} Z_{c_{i,j}} Z_{d_{i,j}} X_{e_{i,j}} .
\end{equation}
Any single physical error that flips  a logical $\overline Z_b$ or $ \overline Z_d$ outcome  also flips one of the $S_c$'s and can be detected (but not corrected) by the measurement. At the final readout, a nontrivial $S_{c_{i,j}}$ indicates a possible error on only 4 adjacent logical $\overline Z_{b_{i,j}}, \overline Z_{d_{i,j}}, \overline Z_{b_{i,j-1}}, \overline Z_{d_{i-1,j}}$ in the torus form. Each logical  bit is accepted only when  the two $S_c$ checks capable of detecting a single  error that flips that  bit are trivial. The shot overhead for this error-detected logical measurement is therefore independent of the logical circuit volume for any bounded-support logical $Z$ observable, and can be exponential only in the number of logical qubits (but not in logical circuit depth) for general logical $Z$ observables.

\subsection{Fault-tolerant state preparation \label{Sec: FT state prep}} 

Logical state preparation can be performed using standard fault-tolerant procedures~\cite{gottesman1997stabilizer}. Starting from the physical state $|0\rangle^{\otimes n}$, fault-tolerant stabilizer measurements and syndrome-based recovery are used to prepare a state that, with high probability, is in the code space or can be mapped to the code space by an ideal  error correction cycle.   Logical $\overline{Z}$ operators are then measured fault tolerantly (e.g., using Shor-style measurement~\cite{shor1996fault}), followed by conditional logical $\overline{X}$ corrections to prepare the encoded logical zero state.

\section{Logical errors in Banana circuits}
\label{sec:results}

We evaluate logical errors in the planar and thickness-two syndrome-extraction circuits of Sec.~\ref{sec:synd_extract_readout}. For comparison, we simulate a standard 17-qubit syndrome-extraction circuit (`Surface-17') for the distance-three surface code \cite{tomita2014low} under the same noise model and decoding procedure.

\subsection{Memory simulations and joint error rates \label{Sec: memeory sims}}

We use the following circuit-level noise model. Each two-qubit gate is followed by two-qubit depolarizing noise with error probability $p$. Syndrome-ancilla preparation and measurement each have bit-flip probability $2p/3$. An idle qubit undergoes single-qubit depolarizing noise with  probability $p_{\rm idle}$ during a 2-qubit gate or measurement time. Single-qubit gates are assumed error-free and instantaneous. We consider $p_{\rm idle}=p/10$ and $p_{\rm idle}=p/2$ for all three circuits. 

We perform the memory simulation shown in Algorithm~\ref{fig:test_circuit} using \texttt{Stim}~\cite{gidney2021stim}. Each logical qubit $q$ is paired with its own noiseless reference qubit $q'$. Measuring $\overline X_q X_{q'}$ and $\overline Z_q Z_{q'}$ before and after the noisy rounds allows us to identify both $X$ and $Z$ components of a logical Pauli error. Tracking all logical qubits in the same shot also records which logical qubits fail together.

\begin{algorithm}[H]
\caption{Logical memory simulation with $t$ noisy rounds}
\label{fig:test_circuit}
\begin{algorithmic}[1]
\State Reset all physical qubits to $0$.
\State Perform an ideal syndrome-extraction round to obtain the initial generalized syndrome $s_0$ (stabilizer outcomes and, where applicable, flag outcomes).
\State For each logical qubit $q$, add a reference qubit $q'$ in the $0$  state, and measure the commuting operators $\overline X_q X_{q'}$, $\overline Z_q Z_{q'}$ noiselessly. Record the resulting parity bits $x_{0,q},z_{0,q}\in \{0,1\}$, respectively.
\State Perform $t$ noisy syndrome-extraction rounds, recording $s_1,\ldots,s_t$. The reference qubits remain noiseless.
\State Perform an ideal syndrome-extraction round to obtain $s_{t+1}$
\State Repeat the measurements of step 3 to obtain $x_{t+1,q},z_{t+1,q}$.
\State Output detectors $d_i=s_i\oplus s_{i+1}$ ($i=0,\dots,t$) and logical flips $x_q=x_{0,q}\oplus x_{t+1,q},\ z_q=z_{0,q}\oplus z_{t+1,q}$ (for all $q$).
\end{algorithmic}
\end{algorithm}

We decode the complete history of detectors using Tesseract~\cite{beni2025tesseract}. Given the circuit's detector error model, Tesseract searches for the most-likely fault configuration consistent with the observed detectors. The logical flips predicted by this configuration are compared with the measured flips $z_q,x_q$. Their difference identifies the logical error $\overline{E}_q(t)\in\{\overline I,\overline X,\overline Y,\overline Z\}$ for each logical qubit, such that $\overline{E}(t)=\bigotimes_{q=1}^{k}\overline{E}_q(t)$ is the joint logical error on the entire block. 

Standard memory benchmarks are based on the joint logical error probability after $t$ rounds \cite{bravyi2024high,old2024liftconnected},
\begin{equation}
 J(t)=\Pr\!\left(\overline E(t)\neq I^{\otimes k}\right),
\end{equation}
which is the probability that at least one logical qubit experiences a logical error. The joint logical error rate $1-e^{-\kappa}$ is then extracted by fitting $J(t)$ to $1- A e^{-\kappa t}$ (for $t\geq 1$), with the parameter $A$ accounting for boundary effects. We then report the \textit{logical error rate per logical qubit}
\begin{equation}
 p_{\rm L}=1-e^{-\kappa/k}.
\end{equation}
This definition allows us to compare code blocks with different numbers of logical qubits; it is motivated by the fact that $k$ independent logical qubits, each with logical error rate $1-e^{-\kappa_1}$, have a joint error rate $1-e^{-\kappa_1 k}$. Note that $p_{\rm L}$ refines the closely related quantity $J(t)/(kt)$, which for Banana extraction circuits scales as $\sim p^2$, independent  of $k=2\ell$ and $t$ (see Appendix \ref{apndx:circuit-locality}). 

\begin{table}[t]
\centering
\setlength{\tabcolsep}{2pt}
\begin{tabular*}{\columnwidth}{@{\extracolsep{\fill}}lcccc@{}}
\hline\hline
 & \multicolumn{2}{c}{$p_{\rm idle}=p/10$} & \multicolumn{2}{c}{$p_{\rm idle}=p/2$} \\
\shortstack[l]{Circuit\\(net rate)} & $p_{\rm L}$ & $p_{\mathrm{L,m}}$ & $p_{\rm L}$ & $p_{\mathrm{L,m}}$ \\
\hline
\noalign{\vskip 2pt}
\shortstack[l]{Planar\\($2/11$)} & $1.33^{+0.04}_{-0.04}$ & $2.84^{+0.09}_{-0.10}$ & $4.72^{+0.06}_{-0.06}$ & $10.40^{+0.14}_{-0.15}$ \\
\noalign{\vskip 2pt}
\shortstack[l]{Thickness-two\\($1/4$)} & $1.37^{+0.04}_{-0.03}$ & $2.90^{+0.07}_{-0.08}$ & $4.02^{+0.05}_{-0.06}$ & $8.82^{+0.13}_{-0.13}$ \\
\noalign{\vskip 2pt}
\shortstack[l]{Surface-17\\($1/17$)} & $1.68^{+0.05}_{-0.06}$ & $1.68^{+0.05}_{-0.06}$ & $3.11^{+0.07}_{-0.07}$ & $3.11^{+0.07}_{-0.07}$ \\
\hline\hline
\end{tabular*}
\caption{Logical error rates in units of $10^{-4}$ for the planar and thickness-two Banana syndrome-extraction circuits on the $4\times4$ torus, compared to the Surface-17 circuit. Physical operations have an error rate of $p=10^{-3}$, and the idle error rate is $p_{\rm idle}$.  We report the logical error rate per logical qubit $p_{\rm L}$ inferred from joint error probabilities, and the mean marginal rate $p_{\mathrm{L,m}}$. The two quantities coincide for Surface-17, which separately encodes each logical qubit. For Banana circuits, we find ratios $p_{\mathrm{L},m}/p_{\mathrm{L}}=2.11-2.2$, approximating the mean number of logical qubits affected by a logical error. Error bars are due to the finite shot number, and correspond to 95\% confidence intervals.}
\label{tab:logical_error}
\end{table}

Results for the $\ell=4\times 4$ torus, based on fitting to $t=1,2,3,4,5,6,8,12$ cycles, and at an error rate  $p=10^{-3}$ are shown in Tab.~\ref{tab:logical_error} and further summarized in Tab.~\ref{tbl:ft_properties}. Despite their superior net rates, at a low idle error $p_{\rm idle}=p/10$, both Banana circuits admit logical error rates $p_{\rm L}$ which are slightly lower than that of the Surface-17 circuit. At a high idle error $p_{\rm idle}=p/2$ both Banana circuits have higher \(p_L\) than Surface-17.

\subsection{Marginal logical error rate}

The joint error probability $J(t)$ counts erred shots while ignoring the weight of logical errors (number of affected logical qubits), which can be large in code blocks encoding many logical qubits, see e.g., \cite{wills2026concatenating,butt2026measurementfree}. The weight of errors is important since logical circuit output can be more sensitive to higher weight errors \cite{granet2025dilution}. Moreover, the presence of high-weight logical errors can pose challenges for logical error reduction strategies, such as logical error mitigation \cite{zhou2025soft,dinca2025confidence,aharonov2025salem,tsubouchi2026syndrome,shutman2026solem,shtanko2026virtual} and code concatenation \cite{wills2026concatenating,hirai2026multiyoked}.

A simple quantity accounting for both the fraction of erred shots \textit{and} the weight of logical errors is the marginal logical probability $\Pr[E_q(t)\ne I]$ for a specified logical qubit $q$. Averaging over $q$ gives the mean marginal logical error probability
\begin{equation}
 m(t)=k^{-1}\sum_{q=1}^{k} \Pr[E_q(t)\ne I]
                =k^{-1}\mathbb E[W(t)],
 \label{eq:banana-mean-marginal}
\end{equation}
where $W(t)={\rm wt}(\overline E(t))$ is the weight of $\overline E(t)$. The second equality follows because a shot with a logical error of weight $W$ affects exactly $W$ of the $k$ possible choices of $q$. Since successful shots have $W=0$, the ratio
\begin{equation}
 m(t)k/J(t)=\mathbb E[W(t)\mid W(t)>0]
 \label{eq:conditional_logical_weight}
\end{equation}
isolates the mean number of affected logical qubits in an erred shot, valued between $1$ and $k$.

To  obtain a per-round version of $m(t)$, we fit the measured $m(t)$ to $ 1-A_me^{-\kappa_mt}$, and define 
\begin{equation}
  p_{\mathrm{L},m}=1-e^{-\kappa_m}.
\end{equation}
This refines the simpler $m(t)/t$, which according to Appendix \ref{apndx:circuit-locality} scales as $\sim p^2$ for Banana extraction circuits, independent of $t$ and $k=2\ell$. 

Results for $p_{\mathrm{L},m}$ are shown in Tab.~\ref{tab:logical_error}. The Surface-17 circuit encodes a single logical qubit, such that $m(t)=J(t)$ and therefore $p_{\mathrm{L},m}=p_{\mathrm{L}}$. The two Banana circuits encode $2\ell=32$ logical qubits, so one may naively expect $p_{\mathrm{L},m}\lesssim 32p_{\mathrm{L}}$. The fact that the estimated average weight of logical errors $p_{\mathrm{L},m}/p_{\rm L}$ ranges from $2.11$ to $2.20$ reflects the strong locality of Banana codes and circuits, but shows that the effective logical error model cannot be approximated as a tensor product over logical qubits.  

\subsection{Joint logical error model}

Taken together, the quantities $J(t)$ and $m(t)$ determine the probability of a logical error and its mean weight. To study logical errors in more detail, we next obtain a full-register per-round logical error channel.

For a logical Pauli string $P$ on all $2\ell$ logical qubits,  let 
\begin{align}
    f_P(t)=\mathbb{E}[(-1)^{\langle E(t),P\rangle}]
\end{align}
be the corresponding Pauli fidelity, where $E(t)$ is the joint logical error  and $\langle E(t),P\rangle=0$ if $E(t)$ commutes with $P$, and $1$ if it anti-commutes. 

\begin{figure}[t]
\centering
\includegraphics[width=\columnwidth]{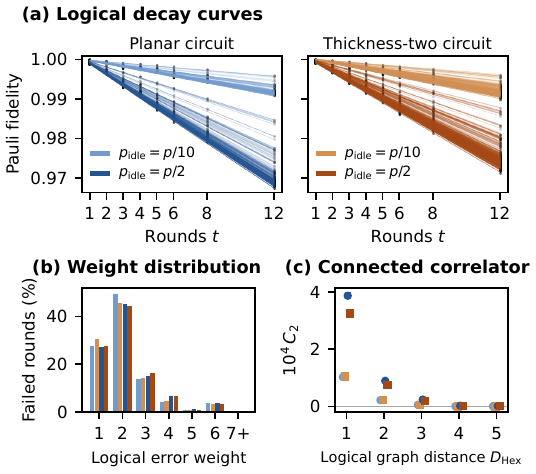}
\caption{Logical error characterization on the $4\times4$ Banana torus. (a) Measured Pauli fidelities at all eight depths (black points) and fitted decays $A_P\lambda_P^t$ (colored curves) for translation classes of weight-one and weight-two logical Pauli strings. The left and right plots show the planar and thickness-two circuits, respectively. Each overlays both idle-error probabilities $p_{\rm idle}$. (b) Logical error weight $W$ conditioned on $W>0$, with weights $\geq 7$  pooled. (c) Connected correlation function $C_2$ of the logical error indicators, averaged over distinct pairs of logical qubits with a given distance $D_{\mathrm{Hex}}$ on the (periodic) honeycomb lattice of logical qubits.}
\label{fig:logical-error-correlations}
\end{figure}

We fit $f_P(t)$ to $A_P \lambda_P^t$ to obtain effective per-round fidelities $\lambda_P$, see Fig.~\ref{fig:logical-error-correlations}(a). To reduce computational costs, we use the translation symmetry of each of our circuits and noise models to group certain Pauli strings $P$ which are known to have identical fidelities. The resulting parameters $\lambda_P$ define a 32-qubit logical Pauli error channel. Figure~\ref{fig:logical-error-correlations}(b) shows the weight distribution ${\rm Pr} (W|\ W>0)$ of logical Paulis in this channel, for the four combinations of extraction circuits and physical idle error rates we consider. We see that errors supported on two logical qubits are dominant, accounting for $44.5$--$49.5\%$ of erred shots. Mean  weights $\mathbb{E}[W|\ W>0]$ are compatible with the ratios $p_{\mathrm{L},m}/p_{\mathrm{L}}$ of Tab.~\ref{tab:logical_error}.

To determine the separation of logical qubits participating in the above correlated logical errors, let $\chi_q$ be the indicator function of logical errors affecting the logical qubit $q$ (so $\chi_q=0$ if $E_q=I$, and $1$ otherwise). Figure~\ref{fig:logical-error-correlations}(c) shows the connected correlation function 
\begin{align}
    C_2(q,q')=\mathbb{E}[\chi_q\chi_{q'}]-\mathbb{E}[\chi_q]\mathbb{E}[\chi_{q'}],
\end{align}
as a function of the separation $D_{\rm Hex}=|q-q'|$ on the hexagonal lattice of logical qubits. We conclude that logical errors in Banana extraction circuits are predominantly supported on pairs of \textit{neighboring} logical qubits, with separation $D_{\rm Hex}=1$.

\section{Discussion}
We introduced Banana codes, a family of distance-three codes with encoding rate \(2/5\), weight-five stabilizer generators, and a block-like structure that allows sufficiently separated errors to be corrected locally. We developed two fault-tolerant syndrome-extraction circuits with different connectivity requirements. The thickness-two circuit pairs syndrome ancillas in neighboring cells so that each serves as a flag for its partner. Including ancillas, it achieves a net encoding rate of \(1/4\) with at most six couplings per qubit. The locally planar flag-bridge circuit achieves a bulk net encoding rate of \(2/11\) using only nearest-neighbor couplings, with an average degree of \(36/11 \approx 3.27\) and a maximum degree of four. This sparse layout may be advantageous on hardware where additional couplers or longer-range interactions increase physical error rates.

The code shows promise for near-term applications. On devices containing 400-550 physical qubits, the proposed realizations could encode approximately one hundred logical qubits. Their high finite-size encoding rate may also make these codes attractive in concatenated architectures. For example,  a  concatenation of two Banana codes  yields a  distance $9$ and an encoding rate $0.16$. Such a self-concatenation is justified precisely because of the local distance of Banana codes which we established, allowing non-neighboring (neighboring) logical qubits from the same `inner' Banana code block to be assigned to neighboring (non-neighboring)  positions in a single `outer' code block. We leave this appealing direction to future work.

This work establishes fault-tolerant syndrome extraction and error-detecting readout for Banana codes, but not a complete fault-tolerant computing architecture. On flexible-connectivity platforms, fully fault-tolerant readout can be implemented using a verified cat state. State injection and magic-state techniques may provide a route toward implementing fault-tolerant logical gates. On planar fixed-connectivity platforms, analogous fault-tolerant gadgets must be implemented without violating planarity or introducing excessive qubit overhead. Moreover, when the code is used as a multi-logical-qubit planar memory, fault-tolerant logical routing will be required to access individual logical qubits.

Our locality proofs use simple and explicit local decoders.
In our numerical simulations, however, the tested local
decoding schemes did not improve the
accuracy-runtime tradeoff over global Tesseract decoding,
whose performance suggests that it already exploits
locality, to some extent. An interesting direction for further work is to explicitly incorporate locality into state-of-the-art decoders in order to improve performance or reduce runtime. In particular, approximate degenerate maximum-likelihood decoders are usually considered too slow to run in real time and even in post-processing for large code blocks, but the small-block-like structure of Banana codes may allow bypassing this generic behavior.

The CPC construction of Banana codes exhibits a structural resemblance to the Hastings-Haah honeycomb Floquet code \cite{hastings2021dynamically}. Specifically, the two-qubit $XX$, $YY$, and $ZZ$ operators underlying the CPC parity checks follow the same pattern on the honeycomb lattice as the checks of the Floquet code. However, these operators play different roles in the two constructions: the Floquet code measures them periodically, whereas Banana codes implement them coherently, together with cross-checks, to define a static stabilizer code. The precise nature of this connection is left for future work.

Overall, Banana codes provide a novel local construction that could inspire new codes on different lattices. Their high rate and locality offer a promising route toward qubit-efficient quantum memories under both flexible and strictly planar connectivity constraints.


\subsection*{Acknowledgments}

We would like to thank Ittai Rubinstein, Eyal Bairey, Ori Alberton, Ilya Gurwich, Itai Arad and Eyal Leviatan for insightful discussions during joint work on related projects.

\subsection*{AI usage}
In the later stages of this project, ChatGPT (OpenAI) was used to assist with manuscript editing and organization, literature searches,  refinement of technical arguments, and software implementation. All scientific results, claims, and final text were reviewed and verified by the authors.

\subsection*{Conflict of Interest}
The authors are employees of Qedma Ltd., a commercial quantum computing company. The methods and systems described in this paper are the subject of U.S. Provisional Patent Application Serial Nos. 64/204,256 and 64/215,479.

\bibliography{bib}

\clearpage
\onecolumngrid
\appendix

\section{weight-rate comparison}
\label{apndx:code-comparison}

We provide here the definitions and bounds underlying
Fig.~\ref{fig:rate-weight}, as well as the codes  we compare to. 

\subsection{Weight-rate bounds}

Following Ref.~\cite{wei2026lowweight}, we define the weight
$w_{\mathrm{max}}(\mathcal S)$ of a stabilizer code as the smallest
possible maximum generator weight over all generating sets of its
stabilizer group $\mathcal S$,
\begin{equation}
    w_{\mathrm{max}}(\mathcal S)
    =
    \min_{\mathcal G:\,\langle\mathcal G\rangle=\mathcal S}
    \max_{g\in\mathcal G}\operatorname{wt}(g).
    \label{eq:optimized-generator-weight}
\end{equation}
Equivalently, $w_{\mathrm{max}}(\mathcal S)$ is the
smallest $w$ for which the stabilizers of weight at most $w$ have
binary rank $n-k$,
\begin{equation}
    w_{\mathrm{max}}(\mathcal S)
    =
    \min\left\{
    w:
    \dim_{\mathbb F_2}
    \operatorname{span}
    \left\{
    S\in\mathcal S:\operatorname{wt}(S)\le w
    \right\}
    =n-k
    \right\}.
    \label{eq:generator-weight-rank}
\end{equation}
Thus, enumerating stabilizers in increasing
weight and testing their span determines the optimum.

For binary stabilizer codes encoding at least one qubit
and having distance $d\ge3$, Ref.~\cite{wei2026lowweight} shows
\begin{equation}
    w_{\mathrm{max}}
    \ge
    \max\left\{
    4,\,
    \left\lceil
        \frac{11n+k+1}{4(n-k)}
    \right\rceil
    \right\},
    \label{eq:general-generator-weight-bound}
\end{equation}
Writing $R=k/n$, Eq.~\eqref{eq:general-generator-weight-bound}
implies
\begin{equation}
    R
    \le
    \frac{4w_{\mathrm{max}}-11}{4w_{\mathrm{max}}+1}
    -
    \frac{1}{(4w_{\mathrm{max}}+1)n}.
    \label{eq:rate-weight-bound}
\end{equation}
In particular,
\begin{align}
    w_{\mathrm{max}}=4:
    &\quad
    R\le\frac{5}{17}-\frac{1}{17n},\\
    w_{\mathrm{max}}=5:
    &\quad
    R\le\frac{3}{7}-\frac{1}{21n}.
\end{align}
Thus, any rate above $5/17\approx29.4\%$ requires
maximum generator weight at least five.
The Banana rate $2/5=40\%$ is $14/15$ of the
asymptotic upper bound $3/7\approx42.9\%$ for
weight-five generators. It is unclear whether the bound is tight or if the Banana rate is optimal. 

For CSS codes, Ref.~\cite{wei2026lowweight} finds a stronger bound,
\begin{equation}
    w_{\mathrm{max}}
    \ge
    \left\lceil
        \frac{3n+k}{n-k}
    \right\rceil,\quad\quad R\le
    \frac{w_{\mathrm{max}}-3}{w_{\mathrm{max}}+1},
    \label{eq:css-generator-weight-bound}
\end{equation}
as well as complete-graph CSS codes saturating the bound for all $w_{\rm max}\geq 4$. In particular, $R>1/3$ already requires
$w_{\mathrm{max}}\ge6$ for CSS codes.

The darker shading in Fig.~\ref{fig:rate-weight}
shows the general exclusion from
Eq.~\eqref{eq:rate-weight-bound}, omitting its
$1/n$ correction, together with the exclusion
of $w_{\mathrm{max}}<4$.
The lighter shading shows the additional CSS exclusion.
Each bound is
drawn as a staircase, extending its value at integer
$w$ over $[w,w+1)$.

\subsection{Comparison codes}

The convolutional points represent asymptotic rates and
generator weights of the families in
Refs.~\cite{ollivier2003convolutional,forney2007convolutional}.
Termination may introduce finite-size corrections.
The lift-connected surface family
$[[5\ell,\ell,3]]$ has maximum generator weight
five~\cite{old2024liftconnected}.
Small members can admit improvements in average
generator weight without changing the maximum-weight
coordinate shown here. The $[[8,2,3]]$ and $[[9,3,3]]$ representatives have
optimized maximum generator weights four and five,
respectively. The representatives labeled Grassl,
$[[10,4,3]]$ and $[[11,5,3]]$, have optimized
maximum weights six and eight,
respectively~\cite{Grassl:codetables}. The XYZ point is the \(\ell=2,\ u_X=u_Y=u_Z=1\) instance of Ref. \cite[Definition~17]{baldelli2026xyz}, for which we verified \([[17,6,3]]\) and \(w_{\max}=5\).
The Bring and rhombic codes have maximum generator
weights five and four,
respectively~\cite{conrad2018small,landahl2020rhombic}.
The directional tile representatives $[[24,4,3]]$
and $[[52,10,3]]$ have optimized maximum weights
seven and nine, respectively~\cite{gu2026nearest}.
The $[[57,9,3]]$ vine representative has optimized
maximum weight eight~\cite{nixon2026vine}.
The distance-three surface and Shor codes have
maximum weights four and six, respectively. Note that generating-set optimization may produce a generating set that differs from published sets. 

\subsection{Planar extraction circuits}

Gold markers in Fig.~\ref{fig:rate-weight} indicate
explicit planar nearest-neighbor syndrome-extraction
circuits with maximum connectivity degree four. The marked constructions include Banana codes,
the surface code, the five-qubit and Steane
implementations of Ref.~\cite{lao2020fault}, and the
directional tile and vine constructions of
Refs.~\cite{gu2026nearest,nixon2026vine}.

The (locally) planar Banana extraction circuit has a net rate of $R_{\mathrm{net}}=2/11\approx18.2\%$ on tori, with eight two-qubit gate layers.
Boundary contributions introduce finite-size corrections for planar patches.

For comparison, the directional tile $[[24,4,3]]$
implementation uses 64 physical qubits and seven
two-qubit gate layers, giving
$R_{\mathrm{net}}=4/64=6.25\%$~\cite{gu2026nearest}.
The $[[57,9,3]]$ vine circuit declares
171 physical sites and uses eight two-qubit gate
layers per extraction round, giving
$R_{\mathrm{net}}=9/171\approx5.3\%$~\cite{nixon2026vine}.
Eleven of these sites do not participate in two-qubit
interactions; omitting them gives a net rate $9/160\approx5.6\%$.

\section{CPC construction\label{apndx:encoder}}
\begin{figure} [!htb]
  \centering
   \begin{center} 
    \includegraphics[scale=0.2]{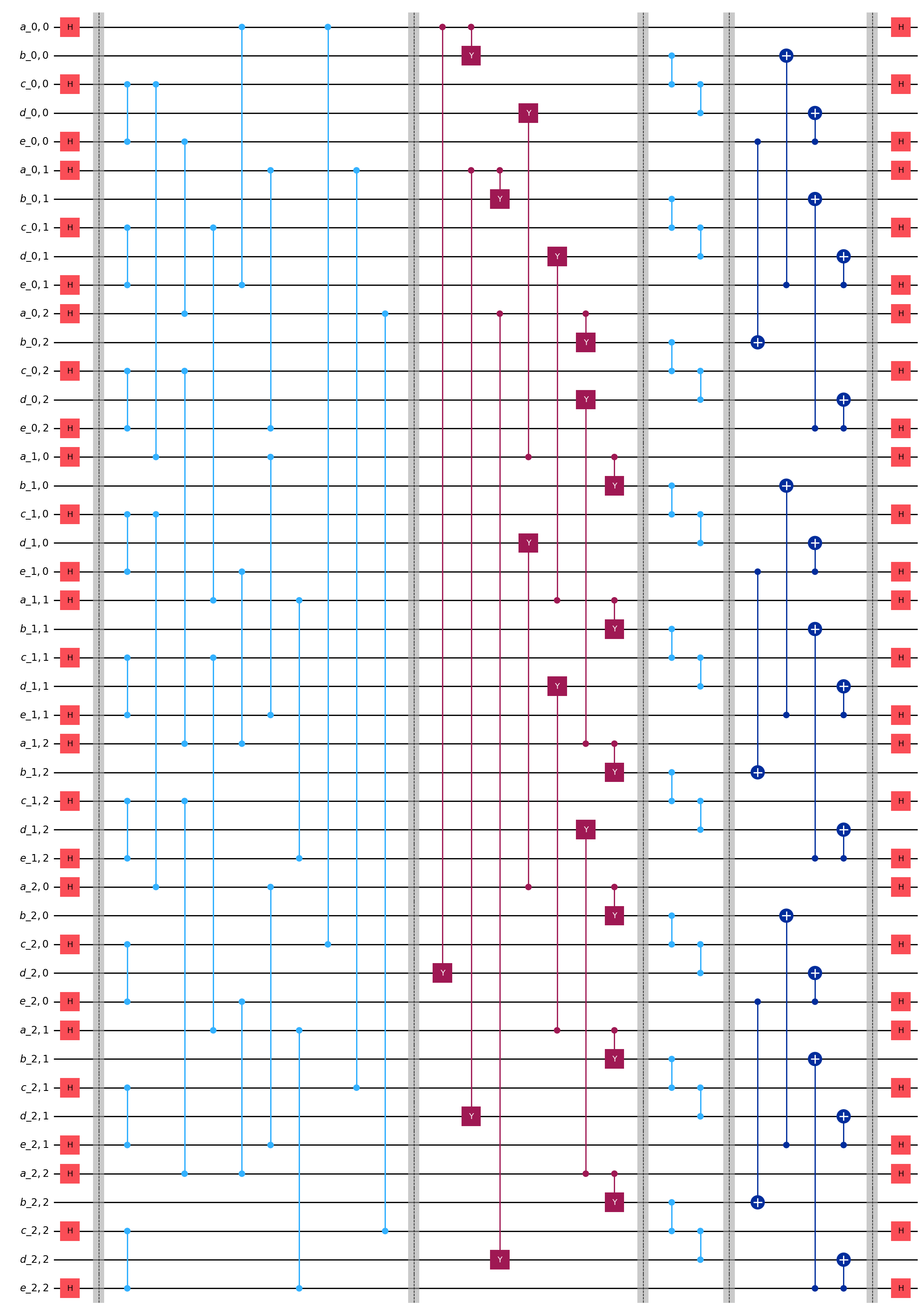}
  \end{center}
  \caption{\label{fig:decoder}Decoder circuit for  $[[45,18,3]]$ torus form. The data qubits are  ${b}_{i,j}, {d}_{i,j}$ and the check qubits are ${a}_{i,j}, {c}_{i,j}, {e}_{i,j}$. Qubits $a,c,e$ coherently measure the Pauli  operators $YY,ZZ,XX$, respectively, on their neighboring $b,d$ data qubits following the second, third, and fourth barrier. The cross-checks are performed after the first barrier.}
\end{figure}

Figure \ref{fig:decoder} shows the decoder  of the $[[45,18,3]]$ Banana code on a torus. The barriers separate the different parity checks and cross checks.

\section{Proof of Proposition \ref{clm:distance3}\label{apndx:distance3}}
\noindent\textbf{Proposition~\ref{clm:distance3}.} For a torus with $\ell=w\times h$ unit cells, and $w,h\ge2$, the code distance is $3$. Thus, the code parameters are $[\![n,k,d]\!]=[\![5\ell,2\ell,3]\!], \ (\ell\geq 4)$.

\begin{proof}
    Recall that the stabilizer group is generated by three types of check operators: 
    \begin{equation}
    \begin{split}
    S_{a_{i,j}}&= Z_{a_{i,j}}X_{c_{i-1,j}}X_{e_{i,j+1}}Y_{b_{i,j}}Y_{d_{i-1,j}} \\
    S_{c_{i,j}}&=Z_{c_{i,j}}X_{e_{i,j}}X_{a_{i,j}}Z_{b_{i,j}}Z_{d_{i,j}} \\
    S_{e_{i,j}}&=Z_{e_{i,j}}X_{a_{i+1,j}}X_{c_{i,j-1}}X_{b_{i,j-1}}X_{d_{i,j}}
    \end{split}
\end{equation}
    To establish that the code has distance three, it suffices to show that all single-qubit Pauli errors have distinct syndromes. We partition these syndromes according to their weights, since only syndromes of equal weight can coincide.

    Among all single-qubit Pauli errors,  only $X_{a_{i,j}}, X_{c_{i,j}}$, and $X_{e_{i,j}}$ produce weight-one syndromes, corresponding to violations of $S_{a_{i,j}}$, $S_{c_{i,j}}$, and $S_{e_{i,j}}$, respectively. Hence, no two single-qubit errors   produce identical weight-one syndromes.

    Figures \ref{fig:synd_weight2} and \ref{fig:synd_weight3} display single-qubit errors on the $(1,1)$ banana that produce syndromes of weight two or three, respectively. By translation invariance, the same patterns apply throughout the code. Inspection of these patterns and their translations shows that, for $w,h\geq2$, all single-qubit Pauli errors have distinct, nonzero syndromes.

Consequently, the code distance is $d\geq3$. Since the logical operators defined in Eq.~\eqref{eq:logicalXZ} have weight three, the distance is exactly $d=3$.

\begin{figure} [!htb]
        \centering
        \includegraphics[width=\linewidth]{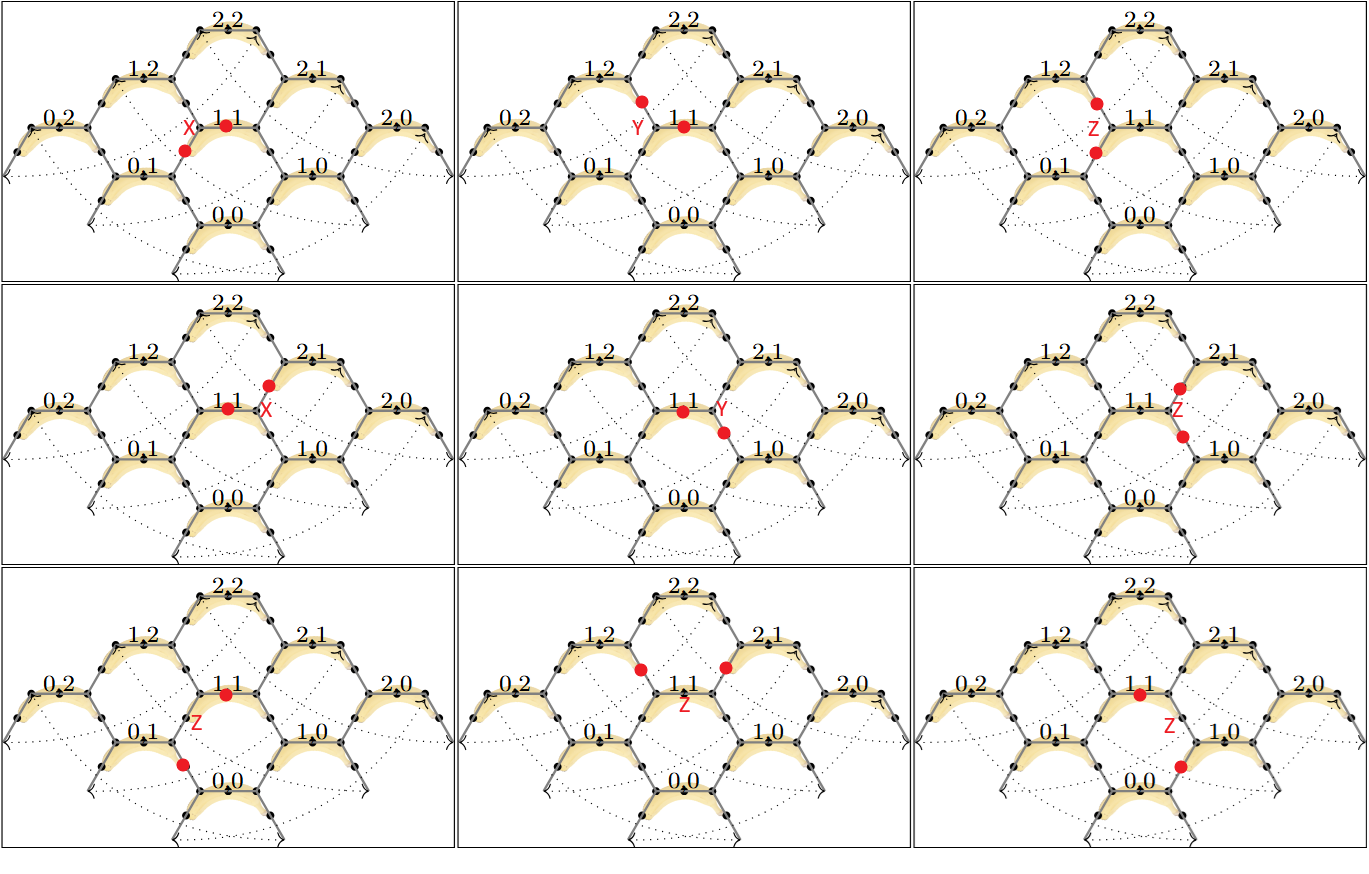}        
        \caption{Weight-two syndromes corresponding to single-qubit errors. Each panel displays one single-qubit error (an $X,Y$ or $Z$ label near a code qubit). Red dots on check qubits correspond to the syndrome bits flipped by the error. The top panels show errors on $b_{1,1}$, the middle row shows errors on $d_{1,1}$, and the bottom row shows $Z$ errors on $a_{1,1},c_{1,1}, e_{1,1}$.}
        \label{fig:synd_weight2}
    \end{figure}    
    
\begin{figure} [!bht]
        \centering
    \includegraphics[width=\linewidth]{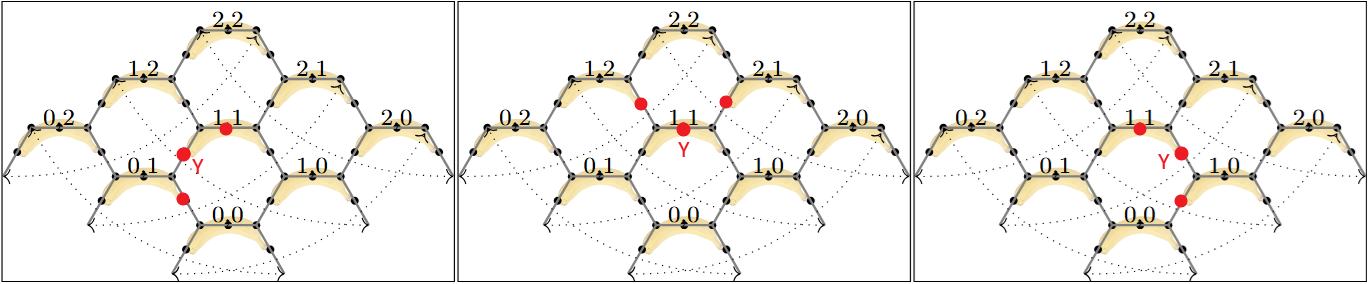}
    \caption{Weight-three syndromes corresponding to single-qubit errors. Each panel displays one single-qubit $Y$ error. Red dots on the check qubits correspond to syndrome bits flipped by the error. From left to right,  $Y$ errors on $a_{1,1},c_{1,1}$ and $e_{1,1}$.    
    \label{fig:synd_weight3}}
\end{figure}

\end{proof}

\section{Local error correction}
\label{apndx:local-distance}

We prove here Proposition~\ref{prop:local-correction} and additional smaller-separation
guarantees. We use the definition of the set of $r$-separated errors $\mathcal E_r$, Pauli weight $\mathrm{wt}_r$ and local distance $d_r$, given in Sec.~\ref{Sec: local EC}.  Throughout, Pauli operators are identified up to global phase. For a Pauli error $E$, write $\sigma(E)$ for the set of violated stabilizer generators, so that
$\sigma(EF)=\sigma(E)\mathbin{\triangle}\sigma(F)$, where $\triangle$
denotes symmetric difference. We write $\operatorname{wt}(E)$ for the
ordinary Pauli weight.

The separation $r$ is measured via the (shortest periodic) Euclidean distance on a flat torus, where the heavy-hex lattice is embedded as in Fig.~\ref{fig:2d3x3}, with unit lattice spacing. The coordinates of the five qubit species within the $(0,0)$ banana can then be chosen as
\begin{align}
  a=(1/2,\sqrt3/2),\quad b=(1,\sqrt3),\quad c=(2,\sqrt3),
 \quad d=(3,\sqrt3),\quad e=(7/2,\sqrt3/2), \label{Eq: coordinates}  
\end{align}
with displacement $(3(i-j),\sqrt3(i+j))$ for banana $(i,j)$. We write $\mathrm{dist}(q,q')$ for the Euclidean distance between physical qubits $q,q'$.

The stabilizer generators 
are listed in  Eq.~\eqref{eq:stabilizers_torus}  and shown in Fig.~\ref{fig:Stabs_and_ops}, each having a (Euclidean) diameter of 3. For each physical qubit $q$, let $\mathcal I(q)$ be its three incident generators and define the set of qubits in their support, 
\[
 B(q)=\bigcup_{S\in\mathcal I(q)}\operatorname{supp}(S).
\]
Inspecting the five qubit species $a,\dots,e$ gives 
\begin{equation}
 \operatorname{diam} B(q)\le\sqrt{21}\approx 4.58.
 \label{eq:local-neighborhood-diameter}
\end{equation}

\subsection{Clustering decoder and minimal-weight uniqueness at separation \texorpdfstring{$r>\sqrt{21}$}{r > sqrt(21)} \label{Sec: r>sqrt21}}

\begin{proof}[Proof of Proposition~\ref{prop:local-correction}]
For $E\in \mathcal E_r$ with $r>\sqrt{21}$, write $E=\prod_{i=1}^k e_i$, where each $e_i$ is a non-identity
single-qubit Pauli at $q_i$, and $k=\operatorname{wt}(E)$.
Since distinct $q_i$ have separation  above $r>3$, no stabilizer generator
contains two of them. Thus their syndrome sets $\mathcal I(q_i)$ are disjoint and there is no syndrome cancellation, $\sigma(E)=\cup_{i=1}^k \sigma(e_i) $.

Now form a `syndrome adjacency graph' with vertices given by the violated stabilizers $\sigma(E)$, and an edge for every pair of such stabilizers with intersecting supports. The connected components of this graph are given precisely by $\sigma(e_i)$. Indeed, the vertices in  each $\sigma(e_i)$ are pairwise connected to each other, since $q_i$ is contained in the supports of all corresponding stabilizers. On the other hand, if an edge connects $\sigma(e_i)$ and $\sigma(e_j)$, then there's a qubit $q$ such that $q_i,q_j\in B(q)$, contradicting  $\mathrm{dist}(q_i,q_j)\geq r>\sqrt{21}$ (Eq.~\ref{eq:local-neighborhood-diameter}). Each connected component therefore corresponds to some single-qubit error $e_i$, so by Appendix \ref{apndx:distance3} it contains 1-3 violated stabilizers which uniquely determine $e_i$ via a short lookup table. 


To prove lowest-weight uniqueness, let $F=\prod_{j=1}^{l}f_j$ be any Pauli error with the same syndrome, $\sigma(F)=\sigma(E)$. A single-qubit factor $f_j$ of $F$
cannot flip checks in two different connected components of $\sigma(E)$: those checks
would share the support qubit $f_j$ and hence be adjacent.
Each connected component $\sigma(e_i)$ therefore requires at least one factor $f_j$, so
\begin{align}
    \operatorname{wt}(F)=l\ge k =\operatorname{wt}(E). 
\end{align}
If equality holds, exactly one factor $f_{i}$ is assigned to each component $\sigma(e_i)$, implying
\begin{equation}
 \sigma(e_i)\subseteq\sigma(f_i).
 \label{eq:local-syndrome-inclusion}
\end{equation}
If $\sigma(e_i)=\sigma(f_i)$, we find $e_i=f_i$. But it may in principle be that $\sigma(f_i)$ contains an extra check $S\notin \sigma(e_i)$, provided this check is canceled by another factor $f_j$. In this case we have 
\begin{equation}
 \begin{gathered}
 \sigma(e_i)\subseteq\sigma(f_i),\qquad
 \sigma(e_j)\subseteq\sigma(f_j),\\
 S\in\sigma(f_i)\cap\sigma(f_j),\qquad
 S\notin\sigma(e_i)\cup\sigma(e_j).
 \end{gathered}
 \label{eq:local-cancellation-pair}
\end{equation}
This scenario can be checked locally: fixing $S$ confines $f_i,f_j$
to its five-qubit support, and each possible $e_i$ and $e_j$ are in the union of the
supports of checks in $\sigma(f_i)$  and $\sigma(f_j)$, respectively. A local brute-force enumeration then shows that 
Eq.~\eqref{eq:local-cancellation-pair} cannot hold when 
$\operatorname{dist}(q_i,q_j)>\sqrt{21}$, proving $F=E$.

Finally, if a nontrivial logical Pauli were a product $E=E_1E_2$ with
$E_1,E_2\in\mathcal E_r$ ($r>\sqrt{21}$), it would imply
$\sigma(E_1)=\sigma(E_2)$. Unique recovery then forces $E_1=E_2$,
so $E=I$. Taking $E_2=I$, this also excludes a non-trivial logical $E=E_1\in \mathcal E_r$. Hence, the $r$-separated local distance satisfies $d_r\ge3$. The logical operators in Eq.~\eqref{eq:logicalXZ}
are products of three single-qubit errors, which are in particular $r$-separated, showing that $d_r\leq d=3$, so $d_r=3$.
\end{proof}

\subsection{Local decoder and minimal weight at separation $ r>4$}

Check qubits $q=q_{\mathrm{ch}}$ (of species $a,c$ or $e$) have one incident stabilizer generator $S_q$
acting as $Z$ and two stabilizers acting as $X$ (Eq.~\eqref{eq:stabilizers_torus}   and Fig.~\ref{fig:Stabs_and_ops}). Consequently, $X_q$ flips only
$S_q$, $Z_q$ flips the other two generators, and $Y_q$ flips all three.
On data qubits $q=q_{\mathrm{da}}$ ( of species $b$ or $d$) the three incident generators act as
$X,Y,Z$, so each non-identity Pauli flips exactly two of them, as shown in Appendix \ref{apndx:distance3}.

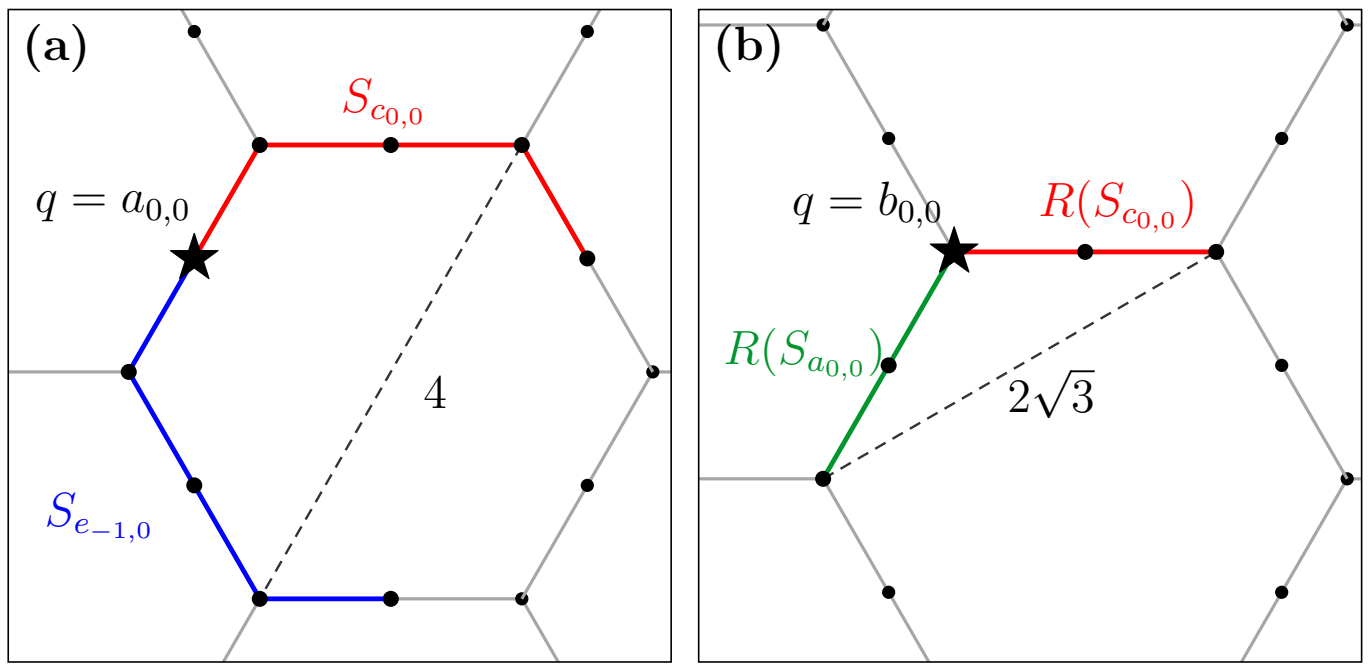
\begin{figure*}[t]
\centering
\resizebox{0.5\textwidth}{!}{%
\begin{tikzpicture}[x=1.15cm,y=1.15cm,
  panel title/.style={anchor=north west,font=\large\bfseries,inner sep=2pt},
  annotation/.style={font=\large,inner sep=1pt},
  support/.style={very thick,line cap=round,line join=round},
  witness/.style={densely dashed,semithick,black!80}]
\def\localmesh#1#2{%
  \begin{scope}[shift={(#1,#2)}]
  \foreach \i in {-2,...,2} {
    \foreach \j in {-2,...,2} {
      \begin{scope}[shift={({3*\i-3*\j+2},{1.73205*(\i+\j)})}]
        \draw[gray!70,thick] (2,0)--(1,1.73205)--(-1,1.73205)--(-2,0);
        \foreach \p in {(1.5,.866025),(1,1.73205),(0,1.73205),(-1,1.73205),(-1.5,.866025)}
          \fill \p circle (1.65pt);
      \end{scope}
    }
  }\end{scope}}
\def\candidate{\node[inner sep=0pt] at (0,0) {\Large$\bigstar$};}
\begin{scope}
  \clip (-1.42,-3.08) rectangle (3.64,1.9);
  \localmesh{-.5}{-.866025}
  \draw[support,red] (0,0)--(.5,.866025)--(2.5,.866025)--(3,0);
  \draw[support,blue] (0,0)--(-.5,-.866025)--(.5,-2.598076)--(1.5,-2.598076);
  \draw[witness] (2.5,.866025)--(.5,-2.598076);
  \foreach \p in {(.5,.866025),(1.5,.866025),(2.5,.866025),(3,0),(-.5,-.866025),(0,-1.73205),(.5,-2.598076),(1.5,-2.598076)}
    \fill \p circle (2pt);
  \candidate
  \node[panel title] at (-1.38,1.86) {(a)};
  \node[annotation] at (-.62,.38) {$q=a_{0,0}$};
  \node[annotation,text=red] at (1.45,1.18) {$S_{c_{0,0}}$};
  \node[annotation,text=blue] at (-.72,-1.98) {$S_{e_{-1,0}}$};
  \node[annotation] at (1.84,-1.02) {$4$};
\end{scope}
\draw[thin] (-1.42,-3.08) rectangle (3.64,1.9);
\begin{scope}[xshift=6.67cm,yshift=.0575cm]
  \begin{scope}
    \clip (-1.95,-3.13) rectangle (3.11,1.85);
    \localmesh{-1}{-1.73205}
    \draw[support,green] (0,0)--(-1,-1.73205);
    \draw[support,red] (0,0)--(2,0);
    \draw[witness] (-1,-1.73205)--(2,0);
    \foreach \p in {(-.5,-.866025),(-1,-1.73205),(1,0),(2,0)}
      \fill \p circle (2pt);
    \candidate
    \node[panel title] at (-1.91,1.81) {(b)};
    \node[annotation] at (-.66,.36) {$q=b_{0,0}$};
    \node[annotation,text=green] at (-1.14,-.78) {$R(S_{a_{0,0}})$};
    \node[annotation,text=red] at (1.25,.35) {$R(S_{c_{0,0}})$};
    \node[annotation] at (.74,-1.08) {$2\sqrt{3}$};
  \end{scope}
  \draw[thin] (-1.95,-3.13) rectangle (3.11,1.85);
\end{scope}
\end{tikzpicture}}
\caption{Local geometry underlying Proposition~\ref{prop:local-four}.
The star marks the candidate error site $q$. The dashed segment joins a farthest pair of alternative sites, one from each highlighted support.
\textbf{(a)} The two stabilizers acting as $X$ on the check qubit $q=a_{0,0}$ intersect only at $q$. The maximum distance between alternative sites is $4$.
\textbf{(b)} For the data qubit $q=b_{0,0}$, the colored lines show the reduced supports $R(S)$ of two incident stabilizers after check-qubit $Y,Z$ errors have been removed. The maximum distance between alternative sites is $2\sqrt{3}$.}
\label{fig:local-decoder-geometry}
\end{figure*}

We establish a weaker recovery guarantee at separation $4<r\leq \sqrt{21}$ using the following two neighborhoods. For a check qubit $q_{\mathrm{ch}}$, let $S,T$ be its two incident generators acting
as $X$ on $q_{\mathrm{ch}}$. Their supports intersect only at $q_{\mathrm{ch}}$, and
\begin{equation}
 \max_{\substack{u\in\operatorname{supp}(S)\setminus\{q_{\mathrm{ch}}\}\\
                  v\in\operatorname{supp}(T)\setminus\{q_{\mathrm{ch}}\}}}
 \operatorname{dist}(u,v)\le4,
 \label{eq:local-check-pair}
\end{equation}
see Fig.~\ref{fig:local-decoder-geometry}a. For a generator $S$, let $R(S)$ denote its `reduced support', consisting of its three central qubits (its own check qubit $q_{\mathrm{ch}}$ and its
two data qubits). For any two incident generators $S,T$ of a data qubit
$q_{\mathrm{da}}$ (of species $b$ or $d$), the \textit{reduced} supports intersect only at $q_{\mathrm{da}}$, and
\begin{equation}
 \max_{\substack{u\in R(S)\setminus\{q_{\mathrm{da}}\}\\
                  v\in R(T)\setminus\{q_{\mathrm{da}}\}}}
 \operatorname{dist}(u,v)\le2\sqrt3\approx3.46,
 \label{eq:local-data-pair}
\end{equation}
see Fig.~\ref{fig:local-decoder-geometry}b. 

\begin{proposition}[Local decoder and code distance at  separation $r>4$]
\label{prop:local-four}
There is a local three-pass decoder that recovers every Pauli
error $E\in \mathcal E_r$ with separation $r>4$. Such an error is therefore uniquely determined by its syndrome $\sigma(E)$, implying $d_r=3$ for every $r>4$.
\end{proposition}
\begin{proof}
Since $r>3$, no stabilizer generator  overlaps  two erroneous qubits. In the first pass, for each
check qubit $q=q_{\mathrm{ch}}$, inspect the two checks in
Eq.~\eqref{eq:local-check-pair}. If both are violated, their violations
cannot come from distinct errors: those errors would be at distance
at most $4$ (see Fig.~\ref{fig:local-decoder-geometry}a). Their only common support site is $q$, so a $Y_q$ or $Z_q$
error is forced. The syndrome bit of the stabilizer $S_q$ distinguishes them.
Identify all such single-qubit errors in parallel and subtract their syndromes from $\sigma(E)$ to obtain $\sigma'(E)$.

In the second pass, inspect pairs of violated checks $S,T$ in $\sigma'(E)$, incident
to each data qubit. Since check-qubit $Y$ and $Z$ errors were removed in the first pass, there must be an erred qubit in each reduced support, $q\in R(S),q'\in R(T)$. The separation $r>4$ and Eq.~\eqref{eq:local-data-pair} then  force their common
data qubit $q=q'=q_{\mathrm{da}}$ to be erroneous. The violated pair uniquely specifies the Pauli error on $q_{\mathrm{da}}$. Identify these single-qubit errors in parallel and subtract their syndromes from $\sigma'(E)$ to obtain $\sigma''(E)$.

The residual syndrome $\sigma''(E)$ is purely due to check-qubit $X$ errors; in the third pass, each remaining
violated check $S_q$ identifies the corresponding error $X_q$.

The above three-pass local decoder therefore recovers every $r>4$-separated error, proving 
syndrome injectivity on $\mathcal E_r$. As in Appendix \ref{Sec: r>sqrt21}, this implies $d_r=3$ for $r>4$.
\end{proof}

Note that, for separation  $r>\sqrt{21}$, the three-pass decoder reproduces the output of the simpler clustering decoder, due to their uniqueness guarantees. 

\begin{proposition}[Minimum ordinary weight]
\label{prop:local-four-weight}
Every Pauli error with separation $r>4$ has minimum ordinary weight among all errors with its syndrome.
\end{proposition}
\begin{proof}
For each single-qubit error $e$, assign nonnegative `charges'
$\lambda_e(g)$ to its violated checks. A check-qubit $X$ or $Y$ error
places charge one on its own check. A check-qubit $Z$ error, or any
data-qubit Pauli, places charge $1/2$ on each of its two violated checks.
In all cases $\sum_g\lambda_e(g)=1$.

Let  $E=\prod_i e_i\in \mathcal E_r$ with $r>4$, and define $\lambda_E(g)=\sum_i\lambda_{e_i}(g)$. 
For any single-qubit Pauli $f$, we find
\begin{equation}
 \sum_{g\in\sigma(f)}\lambda_E(g)\le1.
 \label{eq:local-charge-bound}
\end{equation}
To verify this inequality, we use a local brute-force enumeration:  up to translation, there are fifteen
possible single-qubit errors $f$. For each of these, it suffices to consider $>4$-separated errors $E$ in the union of the supports of checks
in $\sigma(f)$, containing at most eleven qubits.

There is no syndrome cancellation in $E$, since each generator has
diameter $3$, so
\begin{align}
    \operatorname{wt}(E)
    =\sum_i\sum_{g\in\sigma(e_i)}\lambda_{e_i}(g)
    =\sum_i\sum_{g\in\sigma(E)}\lambda_{e_i}(g)
    =\sum_{g\in\sigma(E)}\lambda_{E}(g).
\end{align}
For any $F=\prod_j f_j$ with $\sigma(F)=\sigma(E)$, we then have 
\begin{align}
 \operatorname{wt}(E)
 =\sum_{g\in\sigma(E)}\lambda_E(g)
  =\sum_{g\in\sigma(F)}\lambda_E(g)
 \le\sum_j\sum_{g\in\sigma(f_j)}\lambda_E(g)
 \le\operatorname{wt}(F),
\end{align}
where the first inequality accounts for possible syndrome-cancellations in $F$, and the second follows from Eq.~\eqref{eq:local-charge-bound}. 
\end{proof}

\subsection{Examples and sharpness}

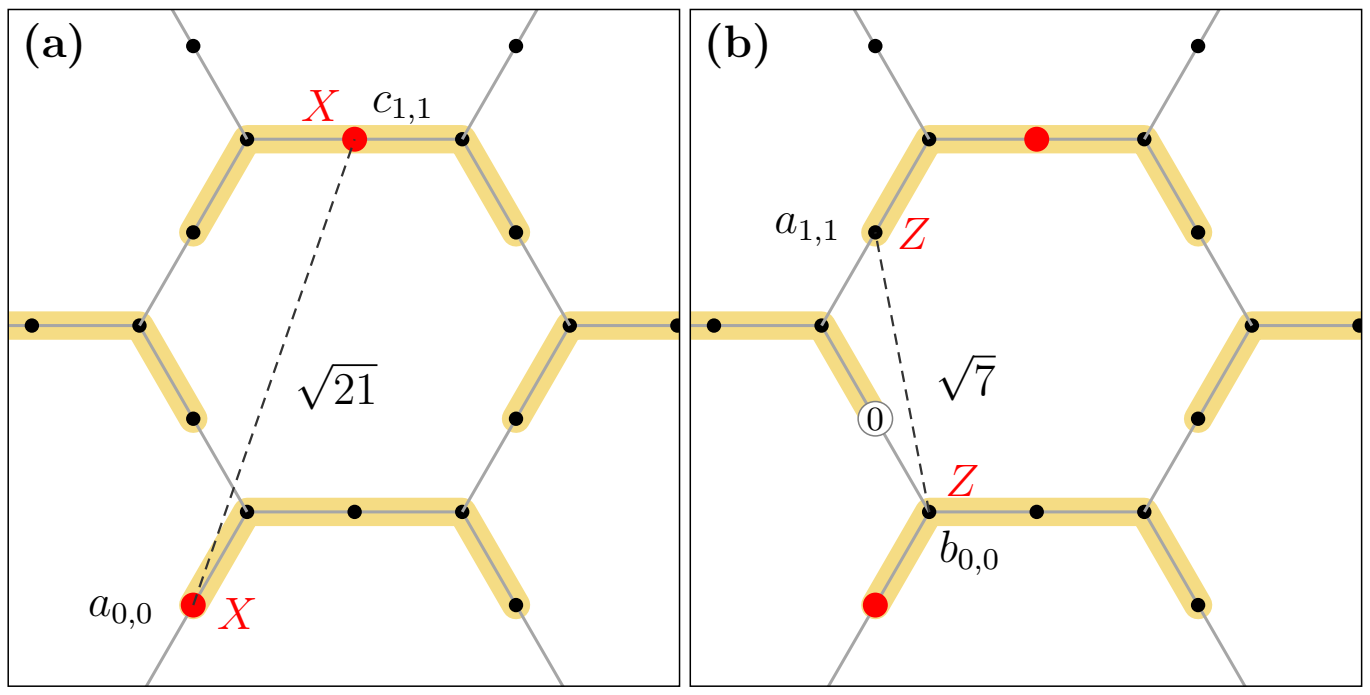
\begin{figure*}[t]
\centering
\resizebox{0.5\textwidth}{!}{%
\begin{tikzpicture}[x=1cm,y=1cm,
  panel title/.style={anchor=north west,font=\large\bfseries,inner sep=2pt},
  annotation/.style={font=\large,inner sep=1pt},
  error label/.style={text=red,font=\large,inner sep=1pt},
  witness/.style={densely dashed,semithick,black!80}]
\definecolor{tiebanana}{RGB}{245,220,132}
\foreach \panel/\offset in {a/0,b/6.34} {
  \begin{scope}[shift={(\offset,0)}]
    \begin{scope}
      \clip (-3.22,-1.62) rectangle (3.02,4.67);
      \foreach \i/\j in {0/0,1/1,0/1,1/0} {
        \begin{scope}[shift={({3*(\i-\j)},{1.73205*(\i+\j)})}]
          \draw[tiebanana,line width=7.5pt,line cap=round,line join=round]
            (-1.5,-.866025)--(-1,0)--(1,0)--(1.5,-.866025);
        \end{scope}
      }
      \foreach \i in {-2,...,2} {
        \foreach \j in {-2,...,2} {
          \begin{scope}[shift={({3*(\i-\j)},{1.73205*(\i+\j)})}]
            \draw[gray!70,thick] (-2,-1.73205)--(-1,0)--(1,0)--(2,-1.73205);
            \foreach \p in {(-1.5,-.866025),(-1,0),(0,0),(1,0),(1.5,-.866025)}
              \fill \p circle (1.9pt);
          \end{scope}
        }
      }
      \fill[red] (-1.5,-.866025) circle (3.3pt);
      \fill[red] (0,3.46410) circle (3.3pt);
      \node[panel title] at (-3.17,4.62) {\textbf{(\panel)}};
      \if a\panel
        \draw[witness] (-1.5,-.866025)--(0,3.46410);
        \node[error label,anchor=west] at (-1.32,-.94) {$X$};
        \node[error label,anchor=south east] at (-.08,3.59) {$X$};
        \node[annotation,anchor=east] at (-1.82,-.94) {$a_{0,0}$};
        \node[annotation,anchor=south west] at (.12,3.56) {$c_{1,1}$};
        \node[annotation] at (-.17,1.17) {$\sqrt{21}$};
      \else
        \draw[witness] (-1,0)--(-1.5,2.598075);
        \node[error label,anchor=south west] at (-.89,.11) {$Z$};
        \node[error label,anchor=west] at (-1.34,2.59) {$Z$};
        \node[annotation,anchor=north west] at (-.95,-.13) {$b_{0,0}$};
        \node[annotation,anchor=east] at (-1.78,2.62) {$a_{1,1}$};
        \node[annotation] at (-.66,1.25) {$\sqrt7$};
        \node[circle,draw=gray,fill=white,font=\small,inner sep=.6pt] at (-1.5,.866025) {$0$};
      \fi
    \end{scope}
    \draw[thin] (-3.22,-1.62) rectangle (3.02,4.67);
  \end{scope}
}
\end{tikzpicture}}
\caption{Minimum-weight ambiguity at separation exactly $\sqrt{21}$,
Eq.~\eqref{eq:local-minimum-tie}. Red Pauli letters indicate physical errors beside the labeled qubits.
Red dots mark violated checks.
\textbf{(a)} $E=X_{a_{0,0}}X_{c_{1,1}}$ has separation $\sqrt{21}>4$.
\textbf{(b)} $F=Z_{b_{0,0}}Z_{a_{1,1}}$ has separation $\sqrt7$; its two
contributions at $S_{e_{0,1}}$ cancel. Both errors have the same syndrome
and minimum weight two by Proposition~\ref{prop:local-four-weight},
but differ logically. Proposition~\ref{prop:local-four} selects $E$
under the separation promise, whereas the uniqueness conclusion of
Proposition~\ref{prop:local-correction} requires separation strictly
larger than $\sqrt{21}$.}
\label{fig:local-minimum-tie}
\end{figure*}

At separation exactly $\sqrt{21}$, uniqueness among all minimum-weight
explanations can fail. On a $4\times4$ torus, consider
\begin{equation}
 E=X_{a_{0,0}}X_{c_{1,1}},\qquad
 F=Z_{b_{0,0}}Z_{a_{1,1}},
 \label{eq:local-minimum-tie}
\end{equation}
shown in Fig.~\ref{fig:local-minimum-tie}. Their minimum separations are $\sqrt{21}$ and $\sqrt7\approx2.65$,
respectively, and both have syndrome
$\sigma=\{S_{a_{0,0}},S_{c_{1,1}}\}$.
Since $E$ is $>4$-separated, the three-step decoder recovers it from $\sigma$, and Proposition~\ref{prop:local-four-weight} proves that  weight
two is minimal for this syndrome. The product $EF$ anti-commutes with
$\overline X_{b_{0,0}}=X_{b_{0,0}}X_{a_{0,0}}X_{c_{0,0}}$,
so $E$ and $F$ are logically inequivalent. 

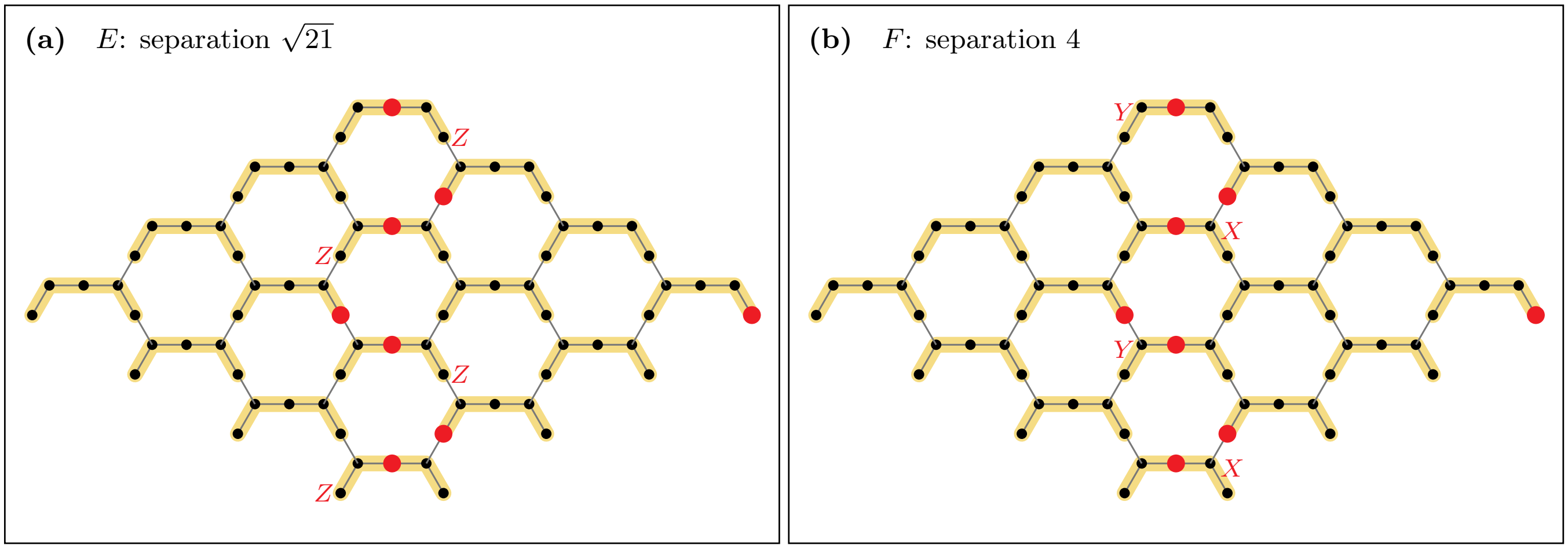
\begin{figure}[t]
\centering
\resizebox{\linewidth}{!}{
\begingroup
\ifdefined\tikzexternaldisable\tikzexternaldisable\fi
\begin{tikzpicture}[x=5.43053bp,y=9.40596bp,
  banana/.style={line width=5bp,line cap=round,line join=round,draw=bananaGold},
  bond/.style={line width=.55bp,draw=black!53},
  pauli/.style={text=bananaRed,inner sep=0pt,font=\fontsize{8bp}{9bp}\selectfont}]
  \definecolor{bananaGold}{RGB}{245,220,132}
  \definecolor{bananaRed}{RGB}{237,28,36}
  \foreach \panel/\offset in {0/0,1/248.46}{
    \begin{scope}[xshift=\offset bp]
      \draw[line width=.5bp] (-19.6,-1.69) rectangle (25.6,16.44);
      \ifnum\panel=0
        \node[anchor=base west,inner sep=0pt] at (-18.5,15)
          {\textbf{(a)}\quad $E$: separation $\sqrt{21}$};
      \else
        \node[anchor=base west,inner sep=0pt] at (-18.5,15)
          {\textbf{(b)}\quad $F$: separation $4$};
      \fi
      \foreach \i in {0,...,3}{
        \foreach \j in {0,...,3}{
          \begin{scope}[shift={({6*(\i-\j)},{2*(\i+\j)})}]
            \draw[banana] (0,0)--(1,1)--(5,1)--(6,0);
            \draw[bond] (0,0)--(1,1)--(5,1)--(6,0);
            \ifnum\i>0 \draw[bond] (0,0)--(-1,-1);\fi
            \ifnum\j>0 \draw[bond] (6,0)--(7,-1);\fi
            \foreach \q in {(0,0),(1,1),(3,1),(5,1),(6,0)}
              \fill \q circle[radius=1.65bp];
          \end{scope}
        }
      }
      \foreach \q in {(6,10),(3,5),(0,6),(24,6),(3,1),(6,2),(3,13),(3,9)}
        \fill[bananaRed] \q circle[radius=2.828bp];
      \ifnum\panel=0
        \foreach \q in {(0,0),(0,8)}
          \node[pauli,anchor=east,xshift=-2bp] at \q {$Z$};
        \foreach \q in {(6,4),(6,12)}
          \node[pauli,anchor=west,xshift=2bp] at \q {$Z$};
      \else
        \foreach \q in {(5,1),(5,9)}
          \node[pauli,anchor=west,xshift=3bp,yshift=-1.5bp] at \q {$X$};
        \foreach \q in {(1,5),(1,13)}
          \node[pauli,anchor=east,xshift=-2bp,yshift=-1.5bp] at \q {$Y$};
      \fi
    \end{scope}
  }
\end{tikzpicture}
\endgroup}
\caption{Sharpness of the separation threshold in
Proposition~\ref{prop:local-four}.
The two four-error patterns of Eq.~\eqref{eq:local-four-obstruction}
are drawn on a $4\times4$ torus; periodic boundary conditions are
implicit. Red letters specify Pauli errors and red dots identify the
(common) nonzero syndrome.
\textbf{(a)} $E$ has minimum separation $\sqrt{21}$.
\textbf{(b)} $F$ has minimum separation $4$.
Their product acts as a nontrivial logical operator with zero syndrome, showing $d_4\le2$.}
\label{fig:local-four-obstruction}
\end{figure}

The condition $r>4$ for $d_r=3$ is also sharp. On the same $4\times4$ torus, take
\begin{align}
 E&=Z_{a_{0,0}}Z_{e_{1,1}}Z_{a_{2,2}}Z_{e_{3,3}},\nonumber\\
 F&=X_{d_{0,0}}Y_{b_{1,1}}X_{d_{2,2}}Y_{b_{3,3}}.
 \label{eq:local-four-obstruction}
\end{align}
These patterns are shown in Fig.~\ref{fig:local-four-obstruction}. Their minimum separations are $\sqrt{21}$ and $4$, respectively.
Their syndromes coincide, but $EF$ anticommutes with
$\overline X_{b_{0,0}}$. Both errors
belong to $\mathcal E_4$, so 
$d_r\le2$ for $r\leq 4$.

\subsection{A size-independent logical-error bound}
\label{apndx:local-error-bound}

To bound logical error rates, we use the clustering decoder
of Proposition~\ref{prop:local-correction}, extended to
arbitrary syndromes. For each connected component of the syndrome, apply the corresponding single-qubit
Pauli if the component is a single-qubit syndrome;
otherwise, apply no correction for that component.
Finally, clear each remaining violated check $S_q$
by applying $X_q$ on its associated check qubit $q$.
Each $X_q$ flips only $S_q$ and commutes with all
logical operators, so this final step
clears the syndrome without changing the logical label.

\begin{definition}[Local stochastic noise]
\label{def:local-stochastic-noise}
A Pauli channel $\sum_E \mathrm{Pr}(E)E$ has local stochastic rate
$p$ if
\begin{align}
\Pr[A\subseteq\operatorname{supp}(E)]
 \le p^{|A|}
\end{align}
for every set of physical qubits $A$.
\end{definition}

We denote by $P_{\mathrm{L}}$ the joint probability of a nontrivial
logical error (after decoding and recovery) on any logical qubit in the block, and by 
$p_{\mathrm{L}}^{(q)}$ the marginal probability that the
logical Pauli acts non-trivially on a specified logical qubit $q$.

\begin{proposition}[Local logical-error bound]
\label{prop:local-error-bound}
Under local stochastic noise with rate $p$, the extended clustering decoder gives
\begin{align}
 P_{\mathrm{L}}
 \le \ell C' p^2,
 \qquad p_{\mathrm{L}}^{(q)}
 \le Cp^2.
\end{align}
\end{proposition}

\begin{proof}
Following Proposition~\ref{prop:local-correction},
an error at a site which is $>\sqrt{21}$-separated from every other erroneous site
forms its own syndrome component and is therefore corrected. Block
failure therefore requires two erroneous sites at separation $\leq \sqrt{21}$.
Using the  lattice coordinates above (Eq.\eqref{Eq: coordinates}), each of the $5\ell$ sites has at most
$36$ other sites within this distance. Counting each unordered pair once, applying Definition~\ref{def:local-stochastic-noise} and using a union bound then gives
$P_{\mathrm L}\leq (5\ell\cdot36/2)p^2=90\ell p^2$.

Now fix a logical qubit $q$ and let $L_q$ be the combined support of
$\overline X_q$ and $\overline Z_q$ in Eq.~\eqref{eq:logicalXZ}.
Let $R_q=\bigcup_{u\in L_q}B(u)$ be the set of sites that share a
stabilizer generator with a site in $L_q$, including $L_q$ itself. Failure on $q$ requires two erroneous sites at separation at
most $\sqrt{21}$,  at least one of which is in $R_q$. Indeed,  every erroneous site in $R_q$ which is more than $\sqrt{21}$ from
every other erroneous site is corrected. Moreover, any  correction on $L_q$ shares a violated
check with an actual error, which therefore lies in $R_q$. That error
forms its own syndrome component, and is corrected by the clustering decoder.
The residual Pauli thus has no support on $L_q$, and the final
syndrome-clearing step therefore commutes with $\overline X_q$ and $\overline Z_q$. Counting the sites in $R_q$ gives $|R_q|\leq 19$ for either logical species, leading to  $p_{\mathrm L}^{(q)}\leq 19\cdot36\,p^2=684p^2$.
\end{proof}

\section{Circuit-level locality}
\label{apndx:circuit-locality}

We extend here the analysis of local error correction in Appendix \ref{apndx:local-distance} to the circuit level setting.

\subsection{Separated circuit faults}

\begin{definition}[Fault histories]
Let $V$ be the set of circuit locations and
$\mathcal A_v$ the allowed nonidentity fault types at
location $v$. A fault history $F$ assigns at most one
fault $f=(v,\alpha)$ to each location.
Its weight is the number of faulty locations.
Write
\[
 D(F)=\bigoplus_{f\in F}D(f),
 \qquad
 L(F)=\bigoplus_{f\in F}L(f),
\]
where $D(f)$ records flipped detectors, including
syndrome differences and flags, and $L(f)$ is the
binary final logical Pauli label.
\end{definition}

Let $\mathcal F^{(1)}$ denote the single-fault histories
and let $0$ denote the empty history. We consider circuits with a `circuit distance' of (at least) 3 \cite{derks2025designing}, such that
\begin{equation}
 D(f)=D(g)\ \Longrightarrow\ L(f)=L(g),
 \qquad f,g\in\mathcal F^{(1)}\cup\{0\}.
 \label{eq:circuit-single-fault}
\end{equation}
This condition is necessary and sufficient for a
detector-only lookup to infer the logical effect of
every history containing at most one fault.
It permits indistinguishable physical faults with
the same logical effect and requires undetected
single faults to be harmless.

\begin{definition}[Influence graph and separation]
For each location $v$, let \(I(v)\) be the set of detectors that can be flipped by any single fault $\alpha$  at \(v\). The influence graph $G$ joins distinct locations whose
influence sets intersect. Let $d_G(u,v)$ denote graph
distance. A history is $r$-separated if its distinct
faulty locations have pairwise $G$-distance at least $r$;
write $\mathcal F_r$ for this family.
The detector graph $H$ joins detectors belonging to
a common influence set $I(v)$.
\end{definition}

These graphs arise from the detector--fault Tanner
graph by grouping fault types at each spacetime
location, then projecting onto locations or detectors.
Logical labels do not create graph edges.

\begin{proposition}[Local correction of circuit faults]
\label{prop:circuit-local-correction}
Assume Eq.~\eqref{eq:circuit-single-fault}.
For every $F\in\mathcal F_3$, local component lookup
returns a minimum-weight explanation $\widehat F$
satisfying
\[
 D(\widehat F)=D(F),
 \qquad L(\widehat F)=L(F).
\]
If $F\in\mathcal F_4$, every minimum-weight explanation
of $D(F)$ has logical label $L(F)$.
\end{proposition}

\begin{proof}
At separation at least three, nonempty single-fault
signatures neither overlap nor connect through an
edge of $H$. They are therefore precisely the
connected components of the nonzero detector record.
Lookup recovers each component's logical label by
Eq.~\eqref{eq:circuit-single-fault}.
A single fault cannot meet two observed components,
so every explanation requires at least one fault per
component; lookup attains this minimum.

Any other minimum-weight explanation likewise assigns
one fault to each component. An additional detector
outside its assigned component must cancel with
another assigned fault. Together with the two actual
faults, these locations form a path of length at most
three in $G$. Separation at least four excludes such
cancellations, so each assigned fault has exactly the
component signature and hence the correct logical label.
\end{proof}

Note that the actual history need not itself have minimum weight:
undetected faults that do not change the logical label can be omitted. 

\begin{definition}[Local circuit distance]
Let $w_{G,r}(F)$ be the minimum number of
$r$-separated layers partitioning $F$. Define
\begin{align}
    d_r^{\mathrm{circ}}
 =
 \min_{\substack{F:D(F)=0\\L(F)\ne0}}w_{G,r}(F). \label{Eq: local circ dist}
\end{align}
\end{definition}

Proposition~\ref{prop:circuit-local-correction} implies
$d_r^{\mathrm{circ}}\ge3$ for $r\ge3$: a harmful
undetected history partitioned into two such layers
would give identical detector records but different
logical labels for two correctable histories.

\subsection{Application to the planar extraction circuit}

We consider the locally planar  flag-bridge circuit of
Sec.~\ref{sec:synd_extract_readout}, with the schedule
in Appendix~\ref{apndx:parallelized_circuits},
a known initial syndrome, and a perfect closing
extraction round. The noise model is as described in Sec.~\ref{Sec: memeory sims}.

A fault has bounded spatial detector influence and
affects detectors only in its round or the next.
Periodicity therefore reduces
Eq.~\eqref{eq:circuit-single-fault} to finitely many
local fault templates. A local brute-force enumeration then verifies Eq.~\eqref{Eq: local circ dist}.

A weight-three logical Pauli inserted in a late
data-idle layer gives a harmful undetected history
with three faults, establishing $d_r^{\mathrm{circ}}=3$
for $ r\ge3$.

\subsection{Reduction to code-capacity}

At code-capacity, locations are physical qubits and
$I(v)$ consists of the checks containing $v$.
Two qubits at $G$-distance at most two belong to a
common incident-check neighborhood, whose Euclidean
diameter is at most $\sqrt{21}$.
Thus Euclidean separation greater than $\sqrt{21}$
implies $G$-separation at least three, recovering
the clustering and minimum-weight guarantees of Proposition~\ref{prop:local-correction}.

\subsection{Logical-error bounds}

Extend component lookup to arbitrary detector records
by assigning the logical label of a representative
single fault to each recognized component and zero
to unrecognized components. Apply the representatives'
final-data Paulis, then clear the residual stabilizer
syndrome using $X$ on the corresponding check qubits.
The perfect closing round supplies the final syndrome;
as in Appendix~\ref{apndx:local-error-bound}, this
completion preserves logical labels.

Assume local stochastic faults of strength $p$, such that 
every specified set of $m$ locations is faulty with
probability at most $p^m$. Let $\Delta$ be the maximum
degree of $G$, let $M=|V|$, and let $B_q$ contain
the locations admitting a fault with a nontrivial
logical label on qubit $q$.

\begin{corollary}[Circuit logical-error bounds]
\label{cor:circuit-local-error-bound}
Let $J(t)$ be the joint local error probability and $m^{(q)}(t)=\Pr[E_q(t)\ne I]$ be the marginal logical error probability of a specific logical qubit $q$.  Under Eq.~\eqref{eq:circuit-single-fault}, the
completed recovery satisfies
\begin{align}
 m^{(q)}(t)
 &\le (\Delta+1)|B_q|\Delta^2p^2=C_{\mathrm{circ}}tp^2,\\
 J(t)
 &\le M\Delta^2p^2/2=C_{\mathrm{circ}}'\ell tp^2.
\end{align}
\end{corollary}

The proof of Proposition~\ref{prop:local-error-bound}
applies with physical qubits replaced by circuit
locations and syndromes by detector records.
Equation~\eqref{eq:circuit-single-fault} replaces
single-qubit syndrome injectivity: an isolated fault
and its lookup representative have the same logical
label, even when they are physically different. For the stated circuit with $T$ noisy rounds, the
local fault enumeration gives $M=84\ell T,\ 
 \Delta\le362,\ 
 |B_q|\le38T$. 
The absence of a code-size factor in the marginal
bound follows from bounded detector influence and
local logical operators: $B_q$ grows with memory duration $T$, but not with the spatial extent $\ell$ of the code.

\section{Planar Banana code construction\label{apndx:planar}}

\begin{figure} [!htb]
    \centering    \includegraphics[width=1\linewidth, trim = {2.5cm 2cm 1cm 2cm}, clip]{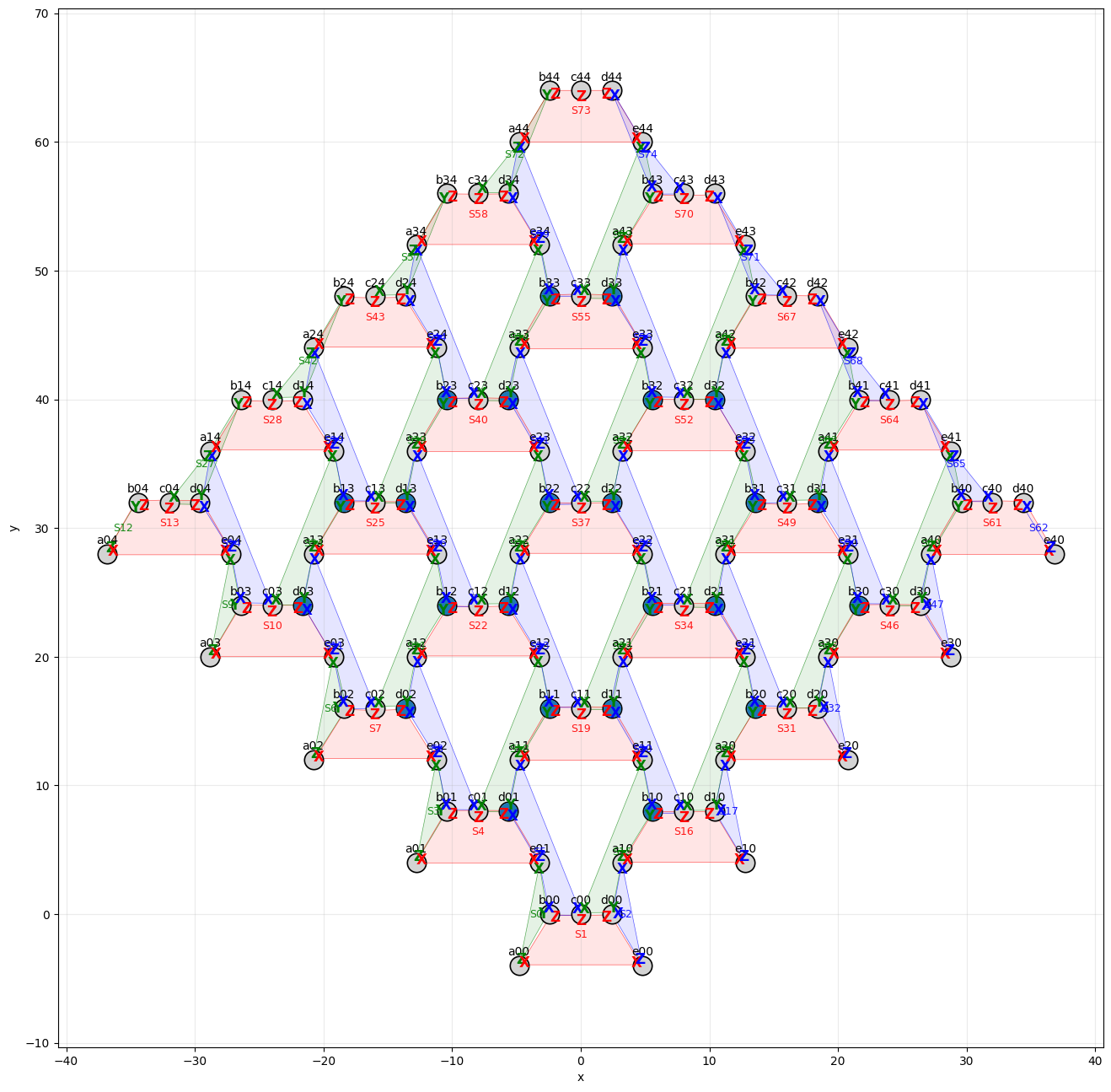}
    \caption{Stabilizers and logical qubits of a $5\times 5$ planar Banana code obtained by cutting its toric form. Each stabilizer is shown as a red, blue, or green polygon on its support, together with the corresponding Pauli operator.  One cut is applied between qubits $a$ and $d$ on the boundary connecting the  top-right side and bottom-left side. The other cut is applied between qubits $b$ and $e$ on the boundary connecting the top-left side with the bottom-right side. All the red stabilizers $S_c$ (red), and the internal $S_a$ (green) and $S_e$ (blue) are preserved in this cut and thus used as  generators of the planar code stabilizer group $S'$. Some fragments of cut stabilizers $S_a$ and $S_e$ with weight 2 or 3 commute with $S'$ and are also added to $S'$. Qubits $b,d$, which are associated with the logical qubits $\overline b, \overline d$ respectively, are colored green if they remain protected against any single-qubit error after the cut, and all their logical Pauli operators commute with $S'$.}
    \label{fig:cut}
\end{figure}

Figure \ref{fig:cut} shows a construction of a $5\times 5$ planar Banana code as described in Section \ref{sec:planar}. The construction was done computationally. First the stabilizers that were not cut were added to the new set of stabilizer generators  $S'$, and then some of the boundary stabilizer fragments which commute with $S'$ were added as well. Boundary stabilizer fragments can be measured by restricting the corresponding toric extraction circuits to interactions within the planar patch, preserving the planar connectivity of the original construction.

To identify the protected logical qubits, we first checked
that their logical Pauli operators commute with every
generator in $S'$. We then enumerated all Pauli operators
of weight at most two that commute with $S'$, and retained
only those logical qubits whose logical Pauli operators
commute with every such operator.

The retained logical qubits, associated with the 
data qubits $b$ and $d$, are colored green in
Fig.~\ref{fig:cut}. The selected stabilizers also admit
planar syndrome extraction using the bulk connectivity
illustrated in Fig.~\ref{fig:planar_syndrome_extraction}(b).

Extrapolating this boundary pattern to $w\times w$ bananas
gives $2(w-1)(w-2)$ retained protected logical qubits,
corresponding to an encoding rate of $\frac{2(w-1)(w-2)}{5w^2}$.
The construction is not restricted to the particular cut or boundary-stabilizer selection illustrated in Fig. \ref{fig:cut}. More generally, different cuts and different mutually commuting subsets of uncut stabilizers and boundary fragments may be selected. For each such selection, the protected logical qubits are identified by the commutation tests described in Sec. \ref{sec:planar}. The remaining encoded degrees of freedom may be treated as gauge qubits. Different selections may yield different numbers of protected logical qubits and different boundary geometries.

\section{Parallelized syndrome-extraction circuits\label{apndx:parallelized_circuits}}

In this appendix, we present the syndrome-extraction circuits for the Banana code, organized into layers of two-qubit gates. We assume that single-qubit gate durations are negligible and that ancilla measurement-and-reset operations (MR) take the same time as two-qubit gates, although these assumptions are strongly hardware-dependent. Importantly, within each layer, each qubit can participate in at most one two-qubit gate.

Table \ref{tbl:synd_extraction_planar} presents a syndrome-extraction schedule for the Banana code on a torus, requiring eight layers of two-qubit gates, and a measurement and reset layer. The numerous idle periods suggest room for further optimization, either through improved gate scheduling or an alternative qubit-connectivity layout.

\begin{table} [!htb]
    \setlength{\tabcolsep}{1pt}
    \centering
  \begin{tabular}{|c|c|c|c|c|c|c|c|c|c|}
    \hline
    Ancilla / layer  & 1 & 2 & 3 & 4 & 5 &6 &7 & 8  & 9 \\ 
    \hline
    $ma_{i,j}$   &  \multirow{2}{*}{H$_{ma_{i,j}}$-$CX_{ma_{i,j}\rightarrow ma'_{i,j}}$}  & $CZ_{a_{i,j}}$ & $CY_{b_{i,j}}$ & $CY_{d_{i-1,j}}$& 
     &   &   &   \multirow{2}{*}{$CX_{ma_{i,j}\rightarrow ma'_{i,j}}$-H$_{ma_{i,j}}$} & MR
    \\ 
    \cline{3-8}\cline{1-1}\cline{10-10}
    $ma'_{i,j}$  &    & $CX_{c_{i-1,j}}$  & $CX_{e_{i,j+1}}$  &   &  &&& &MR
    \\ 
    \hline
    $mc_{i,j}$  &  \multirow{2}{*} {H$_{mc_{i,j}}$-$CX_{mc_{i,j}\rightarrow mc'_{i,j}}$}    & & $CZ_{c_{i,j}}$& $CZ_{b_{i,j}}$ & $CZ_{d_{i,j}}$   &  &  &  \multirow{2}{*} {$CX_{mc_{i,j}\rightarrow mc'_{i,j}}$-H$_{mc_{i,j}}$} &MR
    \\ 
    \cline{3-8}\cline{1-1}\cline{10-10}
    $mc'_{i,j}$   &      &   &   $CX_{a_{i,j}}$& $CX_{e_{i,j}}$ && && &MR
    \\     
    \hline
    $me_{i,j}$  & \multirow{2}{*} {H$_{me_{i,j}}$-$CX_{me_{i,j}\rightarrow me'_{i,j}}$}   &&& &$CX_{b_{i,j-1}}$& $CX_{d_{i,j}}$   & $CZ_{e_{i,j}}$   &   \multirow{2}{*} {$CX_{me_{i,j}\rightarrow me'_{i,j}}$-H$_{me_{i,j}}$} &MR
    \\ 
    \cline{3-8}\cline{1-1}\cline{10-10}
    $me'_{i,j}$  &    & & &    & &$CX_{a_{i+1,j}}$& $CX_{c_{i,j-1}}$&  &MR
    \\     
    \hline
  \end{tabular}
    \caption{Syndrome extraction circuit for the toric form. Each column corresponds to a circuit layer, with single-qubit gates assumed to be instantaneous. Rows correspond to syndrome ancillas $mq_{i,j}$ or flag ancillas $mq'_{i,j}$, with $q\in\{a,c,e\}$. The ancillas apply controlled-Pauli gates to the code qubits (layers 2–7) and interact with one another as part of flagging (layers 1 and 8). The final layer contains measurement and reset. Unless explicitly indicated otherwise, the control qubit is the ancilla associated with the corresponding table row. \label{tbl:synd_extraction_planar} }    
\end{table}

Table~\ref{tbl:thickness2_schedule} gives the syndrome-extraction
schedule for the thickness-two circuit on the torus. Each syndrome
ancilla $mq_{i,j}$ serves as the flag for its partner $mq_{i,\pi(j)}$,
where $\pi(j)=j+(-1)^j$ pairs adjacent columns, and $q\in\{a,c,e\}$. Cell indices are
taken modulo the torus dimensions.

\begin{table}[H]
  \centering
  \setlength{\tabcolsep}{1pt}
  \resizebox{\columnwidth}{!}{%
  \begin{tabular}{|c|c|c|c|c|c|c|c|c|}
    \hline
    Ancilla / layer & 1 & 2 & 3 & 4 & 5 & 6 & 7 & 8 \\
    \hline
    $ma_{i,j}$
      & $H_{ma_{i,j}}$-$CZ_{ma_{i,\pi(j)}}$
      & $CZ_{a_{i,j}}$ & $CY_{b_{i,j}}$ & $CY_{d_{i-1,j}}$
      & $CX_{c_{i-1,j}}$ & $CX_{e_{i,j+1}}$
      & $CZ_{ma_{i,\pi(j)}}$-$H_{ma_{i,j}}$ & MR \\
    \hline
    $mc_{i,j}$
      & $H_{mc_{i,j}}$-$CZ_{mc_{i,\pi(j)}}$
      & $CX_{e_{i,j}}$ & $CX_{a_{i,j}}$ & $CZ_{b_{i,j}}$
      & $CZ_{d_{i,j}}$ & $CZ_{c_{i,j}}$
      & $CZ_{mc_{i,\pi(j)}}$-$H_{mc_{i,j}}$ & MR \\
    \hline
    $me_{i,j}$
      & $H_{me_{i,j}}$-$CZ_{me_{i,\pi(j)}}$
      & $CX_{b_{i,j-1}}$ & $CX_{c_{i,j-1}}$ & $CX_{a_{i+1,j}}$
      & $CZ_{e_{i,j}}$ & $CX_{d_{i,j}}$
      & $CZ_{me_{i,\pi(j)}}$-$H_{me_{i,j}}$ & MR \\
    \hline
  \end{tabular}%
  }
  \caption{Syndrome-extraction schedule for the thickness-two circuit
  on the torus. Each column corresponds to a circuit layer, with
  single-qubit gates assumed to be instantaneous. Rows correspond
  to syndrome ancillas $mq_{i,j}$, with $q\in\{a,c,e\}$. In
  layers 2--6, the ancilla in each row controls the indicated Pauli
  gate on the code qubit in the subscript. In each of layers 1 and 7,
  one mutual-flagging CZ gate is applied per ancilla pair. All ancillas
  receive a Hadamard before the CZ gates in layer 1 and after the CZ
  gates in layer 7. The final layer contains $Z$-basis measurement
  and reset (MR).}
  \label{tbl:thickness2_schedule}
\end{table}

\end{document}